\documentclass[a4paper,11pt]{article}
\pdfoutput=1
\usepackage{jheppub}
\usepackage{booktabs,array}
\usepackage{orcidlink}
\usepackage{indentfirst}

\newcommand{\zb}{\bar z}
\newcommand{\dS}{\mathrm{dS}_3}
\newcommand{\PP}{\mathbb P}
\newcommand{\cA}{\mathcal A}
\newcommand{\sgn}{\operatorname{sgn}}

\title{Landau singularities of celestial amplitudes}

\author{Yang Li\,\orcidlink{0000-0002-5497-2839}}
\affiliation{Department of Physics, Technion -- Israel Institute of Technology, Haifa 3200003, Israel}
\emailAdd{leey0342@gmail.com}

\abstract{We study the Landau singularities of massless celestial amplitudes at non-coincident points. For $n\ge5$ at tree level in a local theory, every generic real singular hypersurface requires a network of touching circles on the celestial sphere. Each circle carries four marked points, including the contacts. At a regular pinch the network describes classical scattering in three-dimensional de Sitter space. We compute the leading term at isolated regular pinches with a well-defined scaling limit and relate the cut at a regular tangency to lower-point amplitudes when the cut product exists. The full singular expansions at tangencies and on both collinear branches, for all channels and weights, determine the rational tree-level amplitudes of Yang--Mills theory and Einstein gravity with $n\ge6$ provided a common Mellin prescription respects weight shifts and simultaneous pole cancellations. At any coupling, momentum conservation forces non-trivial celestial amplitudes with $n\ge4$ in a fixed channel to develop singularities at non-coincident points, suggesting that such non-analyticity is intrinsic to the corresponding celestial CFT correlators.}

\begin{document}
\maketitle
\flushbottom

\section{Introduction}\label{sec:intro}

Celestial amplitudes transform under the Lorentz group as correlators of primary operators on the sphere \cite{Pasterski:2016qvg,Pasterski:2017kqt,Pasterski:2021rjz,Raclariu:2021zjz}. In a unitary Euclidean CFT, normal convergence of the operator product expansion (OPE) \cite{Pappadopulo:2012jk} implies real analyticity at non-coincident points. Celestial amplitudes can be singular there. At four points they are supported on $z=\zb$, i.e., on concyclic points \cite{Pasterski:2017ylz,Lam:2017ofc,Law:2019glh,Mizera:2022sln}. This support is a flat-space analogue of the Lorentzian bulk-point singularity in AdS \cite{Maldacena:2015iua,Lam:2017ofc}. For a related analogy in boost weight see ref.~\cite{Arkani-Hamed:2020gyp}. In split signature the four-point scalar contact and MHV gluon leaf amplitudes have a simple pole at $z=\zb$ on the support of the scale delta function \cite{Mandal:2024zao}. Operators on past and future null infinity can fail to commute at non-coincident points \cite{Cotler:2025npu}, and Ball argued that soft insertions are non-local \cite{Ball:2022bgg}. For five-point support see \cite{Kampf:2023goldstone,Dong:2025qiv}, and for related Carrollian singularities see \cite{Tireli:2026zjk}.

For $n\ge4$ a connected massless amplitude in a fixed channel must be singular at some non-coincident points if it is non-zero on this domain. This follows from momentum conservation at any coupling. At tree level we classify the possible singular hypersurfaces by tracing how propagators and soft boundaries trap the positive-energy contour.

\paragraph{Singularities from translation invariance.} The celestial amplitude is the integral
\begin{equation}\label{eq:mellin}
\tilde\cA_\varepsilon(z_1,\dots,z_n)=\prod_{i=1}^n\int_0^\infty d\omega_i\,\omega_i^{\Delta_i-1}\;\delta^4\Big(\sum_i\sigma_iq_i\Big)\,\mathcal M(\sigma),
\end{equation}
where $\mathcal M$ is the momentum-space amplitude without its momentum-conserving delta function. Particle $i$ has conformal weight $\Delta_i$, energy parameter $\omega_i$ and momentum $p_i=\sigma_iq_i$. Here $q_i=q(z_i)$ is the null vector in the direction $z_i$, and $\sigma_i=\varepsilon_i\omega_i$ with $\varepsilon_i=+1$ ($-1$) for an outgoing (incoming) particle. The signs $\varepsilon=(\varepsilon_1,\dots,\varepsilon_n)$ label the channel. For a homogeneous amplitude we strip off the overall scale integral as in section~\ref{sec:setup}.

By momentum conservation, $\tilde\cA_\varepsilon$ vanishes whenever a circle separates the incoming from the outgoing points \cite{Mizera:2022sln}. These configurations form a non-empty open set in the connected space of non-coincident points.
\begin{center}
\emph{For $n\ge4$, if $\tilde\cA_\varepsilon$ is translation invariant and real-analytic at all non-coincident points, then it vanishes identically there.}
\end{center}
Here translation invariance means the momentum-conserving delta function in eq.~\eqref{eq:mellin}. We consider well-defined connected amplitudes restricted to distinct directions. A non-zero amplitude on this domain therefore has singularities where local Euclidean CFT correlators are ordinarily real-analytic.

This argument applies to each channel separately, and the singularities could still cancel in a sum over channels. Such sums appear if the operators of a CFT are linear combinations of the operators $\mathcal O_i^\pm$ of outgoing and incoming particles,
\begin{equation}\label{eq:introcomb}
\mathcal O_i=\xi_i^+\mathcal O_i^++\xi_i^-\mathcal O_i^-\quad\Rightarrow\quad
\langle\mathcal O_1\cdots\mathcal O_n\rangle=\sum_\varepsilon\xi_\varepsilon\tilde\cA_\varepsilon,\qquad\xi_\varepsilon=\prod_i\xi_i^{\varepsilon_i}.
\end{equation}
In section~\ref{sec:mix} we separate the two signs by translations when the translated and shifted mixtures are independent at the same weight on each mixed leg and their correlators are real-analytic. For exceptional mixtures we give a five-point argument and a tree-level test using the wall coefficients.

\begin{figure}[t]
\centering
\includegraphics[width=0.96\textwidth]{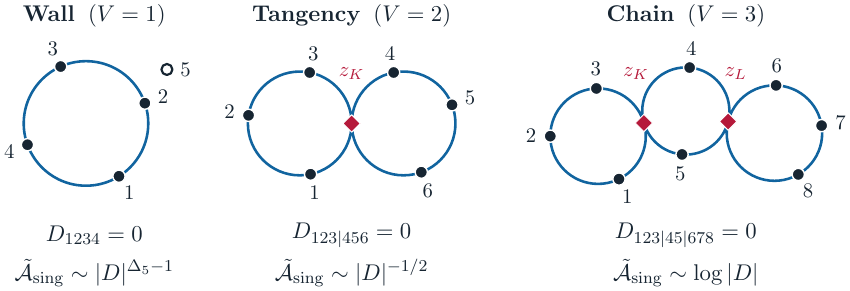}
\caption{The first three Landau networks. Each circle carries four marks, counting external particles (filled dots) and on-shell internal directions (red diamonds). In the left panel particle $5$ (open dot) becomes soft. Each panel gives the defining equation (section~\ref{sec:defn}) and the leading singular behaviour for the corresponding scalar example in the text. We assume a channel admitting the pinch and omit coefficients and phases. The wall term has support on one side only.}
\label{fig:networks}
\end{figure}

\paragraph{Singularities of tree amplitudes.} For $n\ge5$ every generic real singular hypersurface of the tree integrals of section~\ref{sec:definition} or their Laurent coefficients at non-coincident points requires a Landau network. We work at smooth points away from intersections. The network is a tree of $V$ circles through $2V+2$ points, touching at the directions of intermediate particles (figure~\ref{fig:networks}). Energy signs and dynamics decide which networks contribute. Consider an isolated regular pinch at generic weights. Assume the rescaled integral is regular at the physical propagator powers and gives a single non-analytic branch, with a non-integer power and its integer descendants and no logarithms. When there are soft particles we assume this branch comes from their simultaneous soft limit. Then
\begin{equation}\label{eq:main}
\tilde\cA_\varepsilon=f_\varepsilon+|D|^{e}g^\pm_\varepsilon,\qquad e=\sum_{s\in S}\Delta_s+d_S+\frac{V-3}{2}.
\end{equation}
Here $D$ is a real-analytic \emph{defining function} for the network locus $D=0$ (section~\ref{sec:defn}), $\pm=\sgn D$ and $f_\varepsilon,g^\pm_\varepsilon$ are real-analytic through $D=0$, with a common $f_\varepsilon$ on the two sides. We call $e$ the \emph{exponent} and
\begin{equation}\label{eq:coefdef}
c^\pm_\varepsilon=g^\pm_\varepsilon\big|_{D=0}
\end{equation}
the \emph{coefficient} of the leading non-analytic term.

At $D=0$ the particles on the network conserve momentum by themselves. The remaining particles $s\in S$ have $\omega_s=0$ at the pinch. In the region $\omega_s\sim|D|$ the measure contributes $\sum_{s\in S}\Delta_s$ to $e$ and the multi-soft factor contributes its degree $d_S$. The delta function for $V=1$ or the nearly on-shell propagators and their energy integrals for $V\ge2$ give $(V-3)/2$ (section~\ref{sec:landau}). For $c^\pm_\varepsilon\ne0$ the singular term diverges for $\mathrm{Re}\,e<0$ and vanishes for $\mathrm{Re}\,e>0$.

If the soft factor is a monomial $\prod_s\omega_s^{d_s}$, then $d_S=\sum_{s\in S}d_s$, and we write $b_s=\Delta_s+d_s$.

At generic weights we find two departures from eq.~\eqref{eq:main}, both starting at eight points.

\emph{The first} occurs for odd $V\ge3$ with all particles on the network. The exponent $(V-3)/2$ is an integer and the singular term takes the form $g_\varepsilon D^{(V-3)/2}\log(\pm D+i0)$, with $g_\varepsilon$ real-analytic and the sign fixed by the network (sections~\ref{sec:exp} and \ref{sec:coef}, eq.~\eqref{eq:logV}).

\emph{The second} comes from a further pinch on $D=0$. Two on-shell lines meet an external particle at a cubic vertex and are parallel to it. Their poles trap the contour, so some particles off the network can retain finite energies. For an eight-point wall, away from endpoints and resonances, this region can contribute $1/|D|$ for scalars, $\sgn D$ for gluons and $|D|$ for gravitons at $D\ne0$ (section~\ref{sec:coef}, eq.~\eqref{eq:collpowers}, and appendix~\ref{app:coef}).

We call a pinch \emph{regular} if the Landau multipliers are finite, the phase has a non-zero differential with respect to the external positions and the lines joining the circles carry non-zero momenta. In eq.~\eqref{eq:main} the product of on-shell amplitudes at the circles, summed over intermediate states, determines $c^\pm_\varepsilon$ in eq.~\eqref{eq:coefdef}. When soft particles are present we use the first non-zero term in the simultaneous soft expansion of the residue. See eq.~\eqref{eq:cwallgen} for $V=1$, eq.~\eqref{eq:ctan} for $V=2$ and eq.~\eqref{eq:cgen} for larger networks. For $V\ge2$ and monomial soft factors, eq.~\eqref{eq:csoft} sums the soft attachments with a common prescription. The energy signs must alternate around each circle, counting the internal lines (section~\ref{sec:presence}).

Figure~\ref{fig:networks} shows, from left to right, the \emph{wall} ($V=1$), the \emph{tangency} ($V=2$) and the \emph{chain} ($V=3$). They occur already in the five-point contact diagram of $\phi^5$ theory and the diagrams of $\phi^4$ theory with one and two propagators, respectively. In channels admitting the pinch, their singular terms for unit couplings are (sections~\ref{sec:examples} and \ref{sec:coef})
\begin{equation}
\begin{aligned}
&n=5,\quad \mathcal M=1: &&\tilde\cA_\varepsilon\sim|D_{1234}|^{\Delta_5-1}\ \text{on one side},\\
&n=6,\quad \mathcal M=\frac{1}{s_{123}+i0}: &&\tilde\cA_\varepsilon\sim|D_{123|456}|^{-1/2},\\
&n=8,\quad \mathcal M=\frac{1}{(s_{123}+i0)(s_{678}+i0)}: &&\tilde\cA_\varepsilon\sim\log|D_{123|45|678}|,
\end{aligned}
\end{equation}
where $s_{123}=-(p_1+p_2+p_3)^2$ and similarly for $s_{678}$. At $D_{1234}=0$ the first four points are concyclic, particle $5$ becomes soft and the five-point support factors \cite{Kampf:2023goldstone,Dong:2025qiv} jump in the allowed channels. At walls that still admit strictly positive energies, Tireli derived the singular term for time-differentiated Carrollian MHV gluon amplitudes \cite{Tireli:2026zjk}. At $D_{123|456}=0$ the circles $(z_1z_2z_3)$ and $(z_4z_5z_6)$ touch and the internal particle is on shell. At $D_{123|45|678}=0$ a circle through $z_4,z_5$ touches $(z_1z_2z_3)$ and $(z_6z_7z_8)$. Both internal particles are on shell, giving the logarithm. Scalars, gluons and gravitons share the same candidate loci because their tree-level amplitudes reduce to the same integrals with shifted weights (sections~\ref{sec:compl} and~\ref{sec:form}). At $n=4$ the wall has $e=-1$ and gives $\delta(D)$. Section~\ref{sec:int} treats integer weights. We exclude loci of real codimension two or higher.

In section~\ref{sec:landau} we derive these results from eq.~\eqref{eq:mellin}. The Landau equations \cite{Landau:1959fi,Nakanishi:1959jzx,Coleman:1965xm,Eden:1966dnq} give necessary conditions for a pinch, where singularities of the integrand trap the contour in the interior or at the boundary. For Feynman integrals, algebraic and geometric methods for computing Landau singularities \cite{Brown:2009ta,Collins:2020euz,Muhlbauer:2020kut,Mizera:2021icv,Klausen:2021yrt,Bourjaily:2022vti,Flieger:2022xyq,Fevola:2023kaw,Fevola:2023fzn,Helmer:2024wax,Caron-Huot:2024brh,Telen:2024sep,Fevola:2024acq,Correia:2025wtb,Helmer:2025yuf,Helmer:2025ljj,Vergu:2025mag,Hollering:2026gjz,Hollering:2026rlv,Chestnov:2026mpo,Kapranov:2026ohe,Sturmfels:2026ypb} have been used to study analyticity and discontinuities \cite{Abreu:2017ptx,Bourjaily:2020wvq,Mizera:2021fap,Hannesdottir:2021kpd,Correia:2021etg,Hannesdottir:2022bmo,Mizera:2022dko,Hannesdottir:2022xki,Berghoff:2022mqu,Hannesdottir:2024cnn,Britto:2025wzt,Hannesdottir:2025bss,Crisanti:2026cuf}, symbol alphabets \cite{Dennen:2015bet,Dennen:2016mdk,Prlina:2017azl,Prlina:2017tvx,Prlina:2018ukf,Lippstreu:2022bib,Dlapa:2023cvx,Lippstreu:2023oio,Jiang:2024eaj,Hannesdottir:2024hke,He:2024fij,Chicherin:2025cua,Paranjape:2026kix,McLeod:2026kaf,Angelopoulou:2026geq,Larkin:2026ayy}, asymptotic regions and expansions \cite{Arkani-Hamed:2022cqe,Gardi:2022khw,Ma:2023hrt,Gardi:2024axt,Novichkov:2026ids} and integral reduction \cite{Coro:2025kha}. In position space the Landau equations locate potential singularities of perturbative Lorentzian CFT correlators \cite{Maldacena:2015iua} and flat-space boundary correlators of massless contact diagrams \cite{Jain:2023fxc}, as well as possible divergences in the flat-space limit of AdS correlators \cite{Komatsu:2020sag}. Ball et al.\ proposed using Euler integrals to study singularities of celestial scalar--graviton correlators \cite{Ball:2023scalar}. Nenmeli and Zhu suggested a Landau analysis of Carrollian loop amplitudes \cite{Nenmeli:2026ket}. We know of no earlier systematic Landau analysis of eq.~\eqref{eq:mellin} at separated points.

\paragraph{Bulk picture.} Each oriented circle on the celestial sphere corresponds to a point of de Sitter space $\dS$. Away from the light cone, Minkowski space is foliated by $\dS$ and hyperbolic space $H_3$ \cite{deBoer:2003vf,Iacobacci:2022yjo,Furugori:2025xkl}. For split signature see refs.~\cite{Casali:2022fro,Melton:2023bjw}. For contact diagrams the $H_3$ contribution is analytic at separated points, like a local CFT correlator (section~\ref{sec:interp}). The $\dS$ contribution is a formal scattering matrix element with the inherited propagator prescription and contains all singularities at non-coincident points. At a regular tree pinch with finite multipliers and non-zero momenta on the active lines, the network describes classical scattering in $\dS$ in the sense of Coleman and Norton \cite{Coleman:1965xm}. The particles on each circle meet at a vertex, and internal particles follow null geodesics between vertices. In the collinear solution some particles off the network scatter at finite energies at the Minkowski origin. Moschella, Sleight and Taronna found a related role for $\dS$ in the conformal partial waves of four-point amplitudes \cite{Moschella:2026ovn}.

\paragraph{Completeness.} Landau solutions give candidate singularities. One must account for boundaries and limiting configurations and select the physical sheet. For Feynman integrals, principal Landau determinants \cite{Fevola:2023kaw,Fevola:2023fzn} and Whitney stratifications \cite{Helmer:2024wax} address related questions. In section~\ref{sec:compl} we bound the singularities of basic tree integrals using a result of Kashiwara and Kawai on products of powers \cite{kashiwara1979holonomic}. Numerators and two-particle propagators shift the weights, so each diagram gives a finite sum
\begin{equation}
\tilde\cA_\varepsilon=\sum_\zeta R_\zeta(z,\zb)\,\mathcal I_\varepsilon(\Delta+\zeta),
\end{equation}
where the \emph{seed integral} $\mathcal I_\varepsilon(\Delta)$ is eq.~\eqref{eq:mellin} with $\mathcal M$ replaced by the product $\prod_K(s_K+i0)^{-1}$ of the multiparticle propagators, and $s_K=-P_K^2$ with $P_K$ the momentum of the internal line $K$. The coefficients $R_\zeta$ are analytic in $z$ and $\zb$ at non-coincident points. We sum the terms before removing a common analytic regulator, since individual seeds can diverge. The wavefront bound allows the networks and one further type of joint, three circles through a common point. The $i0$ prescription excludes the second family. Exact calculations with Euler characteristics \cite{Fevola:2023fzn,Fevola:2024acq,Telen:2024sep} check the candidate loci for one multiparticle propagator at every $n$, and in further examples (section~\ref{sec:checks}).

\paragraph{Behaviour near the Landau networks.} Section~\ref{sec:form} gives the leading singular term. At a regular pinch the physical-sheet conditions \cite{Hannesdottir:2022bmo,Hannesdottir:2022xki} require the joint configuration of positions and energy rays to lie in the closure of the integration region and the active Schwinger parameters to be positive.

The candidate networks are common to all the theories considered here. The on-shell amplitudes and soft factors distinguish scalars, gluons and gravitons. For gluon and graviton tree amplitudes with $N_\pm$ particles of helicity $\pm$ (all momenta outgoing), the number of circles at a regular pinch with non-zero on-shell residue satisfies
\begin{equation}
V\le\min(N_+,N_-)-1 .
\end{equation}
Thus only walls contribute in this way to MHV amplitudes, and tangencies first become possible for NMHV amplitudes. A regular pinch with $V$ circles requires at least $V+1$ incoming and $V+1$ outgoing particles. With two incoming particles only walls satisfy this rule. Under the reversal and monomial soft-factor assumptions of section~\ref{sec:mix}, a non-zero sum of the form \eqref{eq:introcomb} retains a wall singularity at generic weights. At one loop logarithms can accompany the powers found at tree level.

\paragraph{Unitarity and uniqueness.} At a regular tangency the residue of the on-shell propagator factorizes. For a single line, when the cut product is well defined, half the difference between the $+i0$ and $-i0$ prescriptions gives
\begin{equation}\label{eq:introglue}
\mathrm{Cut}\,\tilde\cA_\varepsilon=-2\pi i\sum_{h,\pm}\int d^2z\;\tilde\cA_L\big(\dots;\mathcal O^\pm_{\Delta,h}(z)\big)\;\tilde\cA_R\big(\mathcal O^\mp_{2-\Delta,-h}(z);\dots\big),
\end{equation}
where the internal operators have opposite energy signs. For several lines the difference telescopes before continuation (section~\ref{sec:glue}). Overlapping singularities require a common regulator compatible with factorization. The cut on both sides fixes the coefficient of an isolated non-integer power without logarithms if the two prescriptions give the phases of $(D\pm i0)^e$. Under the assumptions of section~\ref{sec:recon}, the full singular expansions at tangencies and on both collinear branches, in all channels and at all weights, fix the residues and hence the rational tree-level amplitudes of gluons and gravitons for $n\ge6$. We also relate the wall expansion to the multi-soft expansion.

Our result is a celestial version of tree-level uniqueness. In momentum space, poles and residues determine gluon and graviton tree amplitudes \cite{Benincasa:2007xk,Britto:2005fq,Nutzi:2018vkl}. For inverse-soft constructions see ref.~\cite{Boucher-Veronneau:2011rwd}. Other uniqueness arguments and conjectures use gauge invariance \cite{Arkani-Hamed:2016rak,Rodina:2016jyz}, soft theorems \cite{Rodina:2018pcb}, large-momentum behaviour \cite{Rodina:2016mbk,Carrasco:2019qwr} or, for MHV gravity, zeros of the numerator \cite{Koefler:2024pzv}. Our uniqueness argument does not assume factorization. We use factorization to express the residues in terms of lower-point amplitudes.

\paragraph{Consequences for celestial CFT.} In section~\ref{sec:def} we discuss the implications for a CFT on the sphere. For opposite energy signs of particles 1 and 2 and suitable spectator positions, a singular wall through $z_2$ can enter every disc centred on $z_2$. This obstructs a normally convergent expansion in independent $z_{12}$ and $\zb_{12}$ throughout the punctured disc. We also describe how the shadow, light-ray and Carrollian transforms can change the powers at a wall.

Incoming operators at non-coincident points commute, with graded commutators for fermions. The same holds for outgoing operators. In a Fock description these are two free theories with no coupling between different directions. The interactions enter through the map $\mathbb S$ between them. Under the assumptions of section~\ref{sec:halves}, if $\mathbb S$ maps the algebra of one disc into the algebra of a larger proper disc, then $\mathbb S=1$. This gives a sense in which scattering is non-local on the sphere. For gauge theory and gravity the infrared problem limits the use of this Fock-space argument.

Outgoing correlators with a source that absorbs momentum can be analytic at non-coincident points. With energy signs and Feynman prescription fixed before integration, a residue recovers the momentum-conserving amplitude under the conditions given below. The constructions we compare with \cite{Costello:2022wso,Costello:2022jpg,Costello:2023hmi,Stieberger:2022zyk,Melton:2023bjw,Liu:2025voe} change the background, the momentum constraint or the external states. We propose conditions for a celestial CFT in which the Landau networks constrain the singularities and eq.~\eqref{eq:introglue} supplements the OPE. Section~\ref{sec:disc} discusses open problems.

\section{Celestial amplitudes and translation invariance}\label{sec:setup}
We define the celestial amplitude as an integral over energies. We then calculate the first two Landau networks of the introduction in the simplest amplitudes: the wall at five points, where a particle has zero energy, and the tangency at six points, where a propagator is on shell. The chain, where two propagators are on shell, follows from the general formula in section~\ref{sec:coef}. We also explain the support constraint at any coupling.

\subsection{Definition}\label{sec:definition}
We use the mostly-plus metric and count all momenta as outgoing. As in refs.~\cite{Pasterski:2016qvg,Pasterski:2017ylz}, the momenta are
\begin{equation}
p_i=\sigma_iq_i,\qquad q_i=\big(1+z_i\zb_i,\ z_i+\zb_i,\ -i(z_i-\zb_i),\ 1-z_i\zb_i\big),\qquad q_i\cdot q_j=-2|z_{ij}|^2 ,
\end{equation}
with $\sigma_i=\varepsilon_i\omega_i$. We call a choice of the signs $\varepsilon$ a \emph{channel}. With the $4\times n$ matrix $Q=(q_1,\dots,q_n)$, we write a homogeneous amplitude as
\begin{equation}
\cA=\delta^4(Q\sigma)\,\mathcal M(\sigma),\qquad Q\sigma=\sum_i\sigma_iq_i,\qquad \mathcal M(\lambda\sigma)=\lambda^{d}\mathcal M(\sigma)\quad(\lambda>0),
\end{equation}
and eq.~\eqref{eq:mellin} is its Mellin transform. To integrate over the scale, replace $\sigma$ by $\lambda\sigma$ with $\lambda>0$, where $\sigma$ is now one chosen vector on each ray. Since $\delta^4(Q\sigma)\,d^n\sigma$ has degree $n-4$,
\begin{equation}\label{eq:measure}
\delta^4(Q\sigma)\,d^n\sigma\;\to\;\lambda^{n-5}d\lambda\,d\mu ,
\end{equation}
which defines the measure $d\mu$ on the rays in $\ker Q$. The integrand $\prod_i|\sigma_i|^{\Delta_i-1}\mathcal M$ has degree $\sum_i\Delta_i-n+d$. On $\sum_i\mathrm{Re}\,\Delta_i=4-d$ the scale integral is
\begin{equation}
\int_0^\infty\frac{d\lambda}{\lambda}\,\lambda^{\sum_i\Delta_i-4+d}=2\pi\,\delta\Big(\sum_i\mathrm{Im}\,\Delta_i\Big).
\end{equation}
Borji and Pano studied celestial amplitudes as distributions in the weights \cite{Borji:2024pvg}. We drop this factor and keep
\begin{equation}\label{eq:A}
\tilde\cA_\varepsilon=\int_{C_\varepsilon}d\mu\;\prod_{i=1}^n|\sigma_i|^{\Delta_i-1}\,\mathcal M(\sigma),\qquad
C_\varepsilon=\{\sigma\in\ker Q:\varepsilon_i\sigma_i>0\}/\mathbb R_+ .
\end{equation}
For $\mathrm{rank}\,Q=4$ the region $C_\varepsilon$ is an open polyhedron of dimension $n-5$ when non-empty, and the channel is \emph{open} if $C_\varepsilon\neq\emptyset$. We take generic weights with $\sum_i\Delta_i=4-d$. At tree level this sum is $n$ in Yang--Mills theory and $2$ in Einstein gravity, so $\mathrm{Re}\,\Delta_i=1$ for all $i$ is possible for gluons but not for gravitons.

For a tree diagram
\begin{equation}\label{eq:tree}
\mathcal M=\frac{N(\sigma)}{\prod_K(s_K+i0)},\qquad s_K=-P_K^2,\qquad P_K=\sum_{i\in I_K}\sigma_iq_i ,
\end{equation}
where $I_K$ labels the particles on one side of the massless line $K$. We assume a local representation in which $N$ is polynomial in the energies (or their square roots for spinning particles). Its coefficients are rational in $z_i,\zb_i$ and analytic at non-coincident points.

We fix $\sum_i\omega_i=1$ and continue the weights independently before imposing $\sum_i\Delta_i=4-d$. Cancel common factors in each diagram. At non-coincident points $s_{ij}=4\sigma_i\sigma_j|z_{ij}|^2$, so two-particle denominators only shift the weights and multiply the integrand by angular factors. For the remaining propagators use $(s_K+i0)^{-a_K}$ with the same $a_K$ for each occurrence of $s_K$. From small positive $\mathrm{Re}\,a_K$ and large $\mathrm{Re}\,\Delta_i$ continue the sum meromorphically to $a_K=1$ \cite{Dang:2015powers}. A regular value is path independent. At a pole fix a common generic line $a_K=1+t\,v_K$ and a Laurent coefficient in $t$. The bound on singular hypersurfaces holds for each coefficient. The finite part can depend on the line and need not agree with the limit of a common $i\epsilon$.

Starting at $n=9$, scalar tree integrals can diverge in the interior on an open set of positions. Continuing the weights alone does not regulate this divergence. Suppose a cubic vertex joins particle $j$ to two lines, each carrying the total momentum of at least four external particles. At $P_A=-xp_j$, $P_B=-(1-x)p_j$ with $0<x<1$, both lines are on shell and the scalar integral diverges logarithmically. For gluons and gravitons the three-point amplitudes vanish linearly and quadratically in transverse momentum, respectively, suppressing this divergence.

\subsection{Two examples}\label{sec:examples}

\paragraph{Example 1: a wall at five points.} At $n=5$ momentum conservation fixes the energies up to scale. Let $D^{(i)}$ be the determinant of $Q$ without the column $q_i$. For each component $a$, the following determinant has two equal rows and vanishes,
\begin{equation}
0=\det\begin{pmatrix}q_1^a&\cdots&q_5^a\\ q_1&\cdots&q_5\end{pmatrix}=-\sum_{i=1}^5(-1)^iD^{(i)}q_i^a .
\end{equation}
So $Q\sigma=0$ is solved by
\begin{equation}\label{eq:cramer}
\sigma=\lambda k,\qquad k_i=(-1)^iD^{(i)} .
\end{equation}
The delta function gives $1/\sqrt{\det QQ^T}$, and the length element along $k$ is $|k|\,d\lambda$. By the Cauchy--Binet formula \cite[sec.~0.8.7]{horn2013matrix} these factors cancel,
\begin{equation}
|k|^2=\sum_i\big(D^{(i)}\big)^2=\det QQ^T\quad\Rightarrow\quad\int d^5\sigma\,\delta^4(Q\sigma)F(\sigma)=\int_{-\infty}^\infty d\lambda\,F(\lambda k) .
\end{equation}
So
\begin{equation}\label{eq:n5}
\tilde\cA_\varepsilon=\begin{cases}\prod_{i=1}^5|D^{(i)}|^{\Delta_i-1}\,\mathcal M(\pm k), & \text{if } \pm\varepsilon_ik_i>0 \text{ for all } i,\\ 0, & \text{otherwise.}\end{cases}
\end{equation}
At non-coincident points this is analytic except at $D^{(s)}=0$. The determinants are
\begin{equation}\label{eq:pluecker}
D_{ijkl}\equiv\det(q_i,q_j,q_k,q_l)=8\,|z_{ik}z_{jl}|^2\,\mathrm{Im}\frac{z_{ij}z_{kl}}{z_{ik}z_{jl}} .
\end{equation}
The cross ratio is real exactly when the four points lie on a circle or a line. So $D^{(s)}$ vanishes, and changes sign, when the four points other than $z_s$ are concyclic. The other $D^{(i)}$ keep their signs, so a channel is open on at most one side. In such a channel, the scalar contact amplitude ($\mathcal M=1$) near $D^{(s)}=0$ is
\begin{equation}
\tilde\cA_\varepsilon=\theta\big(\pm D^{(s)}\big)\,|D^{(s)}|^{\Delta_s-1}\prod_{i\ne s}|D^{(i)}|^{\Delta_i-1}
\end{equation}
with the sign fixed by the channel. At $D^{(s)}=0$ particle $s$ has zero energy, $\sigma_s=\lambda k_s=0$. We call the hypersurface $D_{ijkl}=0$ a \emph{wall} (figure~\ref{fig:networks}, left). In eq.~\eqref{eq:main} it has $V=1$, $S=\{s\}$, $b_s=\Delta_s$ and $e=\Delta_s-1$.

The five-point support in eq.~\eqref{eq:n5} agrees with refs.~\cite{Kampf:2023goldstone,Dong:2025qiv} in four dimensions. Choosing a hard leg $r$ with $k_r\ne0$, we require $\varepsilon_i\varepsilon_r k_i k_r>0$ for $i\ne r$.

\paragraph{Example 2: a tangency at six points.} Take six scalars with $\mathcal M=1/(s_{123}+i0)$. Now $\ker Q$ is a plane. Let $k_0,k_1$ be an orthonormal basis of this plane, with $k_0$ in the integration region, and write
\begin{equation}
\sigma=\lambda(k_0+wk_1) .
\end{equation}
Then $\lambda=\sum_i\sigma_ik_{0,i}>0$. With the area element $\lambda\,d\lambda\,dw$ and the same factor from the delta function,
\begin{equation}
d^6\sigma\,\delta^4(Q\sigma)=\frac{\lambda\,d\lambda\,dw}{\sqrt{\det QQ^T}}\quad\Rightarrow\quad d\mu=\frac{dw}{\sqrt{\det QQ^T}} .
\end{equation}
With $\sigma_i(w)=k_{0,i}+wk_{1,i}$ the amplitude is
\begin{equation}\label{eq:n6}
\tilde\cA_\varepsilon=\int_{C_\varepsilon}dw\,\frac{\rho(w)}{s_{123}(w)+i0},\qquad\rho(w)=\frac{1}{\sqrt{\det QQ^T}}\prod_{i=1}^6|\sigma_i(w)|^{\Delta_i-1},
\end{equation}
with the interval $C_\varepsilon=\{w:\varepsilon_i\sigma_i(w)>0\text{ for all }i\}$ and
\begin{equation}
P_{123}(w)=\sum_{i=1}^3\sigma_i(w)q_i=P_0+wP_1,\qquad s_{123}(w)=-(P_0+wP_1)^2 .
\end{equation}
Since $P_{123}=-P_{456}$,
\begin{equation}
P_{123}(w)\in W=\mathrm{span}(q_1,q_2,q_3)\cap\mathrm{span}(q_4,q_5,q_6),
\end{equation}
and a zero of $s_{123}(w)$ is a null direction of the plane $W$. By eq.~\eqref{eq:pluecker},
\begin{equation}
q(z)\in\mathrm{span}(q_1,q_2,q_3)\iff\det(q_1,q_2,q_3,q(z))=0\iff z\in\text{circle }(z_1z_2z_3),
\end{equation}
and similarly for $4,5,6$. The real projective roots of the quadratic, including a possible root at $w=\infty$, correspond to the intersections of the circles. There are two for crossing circles, a double root for tangency and none for disjoint circles. In a chart with $P_1^2\ne0$, completing the square gives
\begin{equation}\label{eq:sw}
\begin{split}
s_{123}(w)&=-P_1^2\Big(w+\frac{P_0\cdot P_1}{P_1^2}\Big)^2+\frac{(P_0\cdot P_1)^2-P_0^2P_1^2}{P_1^2}\\
&=-g\,(w-w_0)^2+\eta\,D_{123|456},\qquad g=P_1^2,\qquad w_0=-\frac{P_0\cdot P_1}{P_1^2} .
\end{split}
\end{equation}
The last term vanishes when the circles touch, and we write it as $\eta\,D_{123|456}$. Here $D_{123|456}>0$ for crossing and $D_{123|456}<0$ for disjoint circles (section~\ref{sec:defn}). Near a real tangency at finite $w_0$, $g,\eta>0$, and $g\eta=1/\det QQ^T$ (section~\ref{sec:coef}). The poles are at
\begin{equation}
w_\pm=w_0\pm\sqrt{\frac{\eta\,D_{123|456}+i0}{g}} .
\end{equation}
If $w_0$ lies inside $C_\varepsilon$, the poles pinch the contour from opposite sides as $D_{123|456}\to0$. Freezing the smooth density at $w_0$ gives the leading singularity from
\begin{equation}\label{eq:pinchint}
\int_{-\infty}^\infty\frac{dw}{-g\,w^2+\eta\,D_{123|456}+i0}=-\frac{\pi}{\sqrt{g\,(-\eta\,D_{123|456}-i0)}}\propto|D_{123|456}|^{-1/2} .
\end{equation}
The singular term uses the average of the density at $w_+$ and $w_-$ multiplying eq.~\eqref{eq:pinchint}. Subtracting the linear interpolant of the density at the two roots cancels the denominator, and the odd part integrates to zero on a symmetric interval about $w_0$. Thus, for an isolated pinch with $w_0$ inside $C_\varepsilon$ (section~\ref{sec:presence}),
\begin{equation}
\tilde\cA_\varepsilon=f_\varepsilon+|D_{123|456}|^{-1/2}\,g^\pm_\varepsilon .
\end{equation}
This is a \emph{tangency} (figure~\ref{fig:networks}, middle). All six particles have non-zero energy, so $S=\emptyset$, $V=2$ and $e=-\tfrac12$ in eq.~\eqref{eq:main}. The circles touch at the point $z_K$ with $P_{123}(w_0)\propto q(z_K)$.

In both examples the amplitude is singular when zeros of the $\sigma_i$ or of $s_K$ trap the integration contour. In general several particles can have zero energy and several propagators can be on shell. We treat this case with the Landau equations.

\subsection{Translation invariance and analyticity}\label{sec:trans}
We restrict the connected amplitude to non-coincident directions. If it is non-zero there and $n\ge4$, it must be singular somewhere on this domain, at any coupling.

\paragraph{Open and closed channels.} Let $\hat n_i\in S^2$ be the direction of particle $i$ and $E_i>0$ its energy. Momentum conservation reads
\begin{equation}\label{eq:hull}
\sum_{\rm in}E_i\,(1,\hat n_i)=\sum_{\rm out}E_j\,(1,\hat n_j) .
\end{equation}
After division by the total energy, strictly positive energies exist precisely when the relative interiors of the two convex hulls intersect. Contact of their boundaries alone can require zero energies. In particular,
\begin{equation}
\tilde\cA_\varepsilon=0\qquad\text{if}\qquad\mathrm{hull}\big(\hat n_{\rm in}\big)\cap\mathrm{hull}\big(\hat n_{\rm out}\big)=\emptyset .
\end{equation}
Two disjoint hulls are separated by a plane, and a plane cuts the sphere in a circle. This gives the circle separation criterion of Mizera and Pasterski \cite{Mizera:2022sln} away from the boundary between open and closed channels.

\paragraph{Analyticity in a fixed channel.} For any fixed $\varepsilon$, the amplitude vanishes on a non-empty open set of configurations. For instance, we can place all incoming points inside a small disc and all outgoing points outside its closure. Since the configuration space of $n$ distinct points on the sphere is connected, real analyticity extends this vanishing to the entire space.
\begin{center}
\emph{For $n\ge4$, if $\tilde\cA_\varepsilon$ is translation invariant and real-analytic at all non-coincident points, then it vanishes identically there.}
\end{center}
This statement leaves terms supported at coincidence unconstrained, as in the free S-matrix.

The argument uses only massless external particles and the factor $\delta^4(\sum_ip_i)$, which is what we mean by translation invariance. The Ward identity at given weights is weaker and admits non-zero analytic solutions at $n=5$. The argument applies at any coupling and weights, including in infrared-divergent theories whenever a finite amplitude retains this factor. For massive conformal primaries the momentum direction is integrated over. The circle criterion then ceases to apply, although mass thresholds can still exclude channels.

\paragraph{Location of the singularities.} At a boundary of an open channel, analyticity fails if the amplitude is non-zero arbitrarily close on the open side. At first contact the hulls share a supporting plane, which cuts the sphere in a circle. Points of the sphere are extreme points of every hull that contains them, so a vertex of one hull cannot lie on the other. Generically the first contact is a crossing of two edges, one with two incoming and one with two outgoing endpoints. So at the boundary
\begin{equation}
D_{ijkl}=0\qquad\text{with alternating signs}\quad\varepsilon_i,\varepsilon_j,\varepsilon_k,\varepsilon_l=+,-,+,-
\end{equation}
around the circle through the four points. These are the walls of Example~1.

The argument relies on the support of a single channel. Integral transforms such as the shadow transform can change this support, while sums over channels can cancel singularities. We discuss both possibilities in section~\ref{sec:def}. In the next section we calculate the singularities at tree level.

\section{Landau analysis}\label{sec:landau}
For $n\ge5$ we locate the possible generic real singular hypersurfaces of eq.~\eqref{eq:A} at non-coincident points. We describe the regular solutions of the Landau equations in terms of touching circles, construct defining functions for the resulting hypersurfaces and interpret the networks as classical scattering processes in $\dS$. We then establish completeness and expand the amplitude near regular pinches.

\subsection{Landau networks}\label{sec:cand}
\subsubsection{Landau equations}
We write the delta function and the propagators in eq.~\eqref{eq:A} as
\begin{equation}
\delta^4(Q\sigma)=\int\frac{d^4y}{(2\pi)^4}\,e^{iy\cdot Q\sigma},\qquad\frac{1}{s_K+i0}=-i\int_0^\infty d\beta_K\,e^{i\beta_K(s_K+i0)} .
\end{equation}
The phase is
\begin{equation}
\Phi=y\cdot\sum_i\sigma_iq_i+\sum_K\beta_K s_K .
\end{equation}
At a regular pinch no infinitesimal contour deformation avoids all poles with the prescribed signs \cite{Landau:1959fi,Collins:2020euz,Hannesdottir:2022bmo}. This gives stationarity of $\Phi$ along the integration face, with finite $(y,\beta)\neq0$ and $\beta_K\ge0$. Let $S$ denote the particles with $\omega_s=0$. Using $\partial s_K/\partial\sigma_i=-2P_K\cdot q_i$ for $i\in I_K$, we obtain
\begin{equation}\label{eq:stat}
\begin{split}
\text{from }y:\quad&\sum_{i\notin S}\sigma_iq_i=0,\\
\text{from }\beta_K:\quad&s_K=0\ \ \text{or}\ \ \beta_K=0,\\
\text{from }\sigma_i:\quad&\Big(y-2\sum_{K:\,i\in I_K}\beta_K P_K\Big)\cdot q_i=0\qquad(i\notin S).
\end{split}
\end{equation}
The bracket is the same for all particles at a vertex $v$. We call it
\begin{equation}
Y_v=y-2\sum_{K:\,v\in I_K}\beta_K P_K ,
\end{equation}
where $v\in I_K$ if $v$ is on the $I_K$ side of $K$. So
\begin{equation}\label{eq:landau}
\begin{split}
&Y_v\cdot q_i=0\quad(i\notin S\ \text{attached to}\ v),\\
&Y_w-Y_v=2\beta_K P_K\quad(K\ \text{from}\ v\ \text{to}\ w,\ v\in I_K),\qquad P_K^2=0\ \ \text{if}\ \beta_K\ne0 .
\end{split}
\end{equation}
The second line is the Coleman--Norton condition \cite{Coleman:1965xm}. With vertices at $-Y_v$, massless particles travel along light rays. The energy integrals give the first line, absent at fixed momenta. For each non-soft particle at $v$, $Y_v$ lies on its \emph{wavefront} $q_i\cdot Y=0$, where the conformal primary wavefunction $(-q_i\cdot Y-i\varepsilon_i0)^{-\Delta_i}$ is singular (section~\ref{sec:interp}).

Non-zero multipliers alone need not constrain the external positions. For a regular singular hypersurface we require a non-zero differential of $\Phi$ in $z_i,\zb_i$ at fixed integration variables. We now derive the corresponding condition $D=0$.

\subsubsection{Circles as points of $\dS$}
To translate $Y_v$ into circles on the sphere, take $0\ne X\in\mathbb R^{1,3}$. Then
\begin{equation}
q(z)\cdot X=a|z|^2+bz+\bar b\zb+c,\qquad X^2=|b|^2-ac,
\end{equation}
with $a,c$ real. For $a\neq0$, $q(z)\cdot X=0$ reads
\begin{equation}
\Big|z+\frac{\bar b}{a}\Big|^2=\frac{X^2}{a^2} .
\end{equation}
On the sphere the locus is a circle for $X^2>0$ (a line for $a=0$), a point for $X^2=0$, and empty for $X^2<0$. Each $X\in\dS$ thus represents an oriented circle \cite{Mizera:2022sln}. It follows that distinct circles touch precisely at null separation for a choice of orientations,
\begin{equation}\label{eq:touch}
X\cdot X'=\pm1\qquad(X^2=X'^2=1).
\end{equation}
The circle through $z_i,z_j,z_k$ has the unnormalized normal $X_{ijk}$ defined by
\begin{equation}
\begin{split}
&X_{ijk}\cdot v=\det(q_i,q_j,q_k,v)\quad\text{for all }v\in\mathbb R^{1,3}\\
&\Rightarrow\quad X_{ijk}\cdot q_l=D_{ijkl},\qquad X_{ijk}^\perp=\mathrm{span}(q_i,q_j,q_k) .
\end{split}
\end{equation}

\subsubsection{Landau networks and counting}
We contract lines with $Y_v=Y_w$, including those with $\beta_K=0$. At a vertex with two distinct non-soft particles, $Y_v$ is orthogonal to two non-parallel null vectors, hence zero or spacelike. In the latter case the circle of $Y_v$ passes through all the non-soft particles there. We first consider regular solutions with spacelike vertices. At $Y_v=0$ a particle can have finite energy without participating in the network (section~\ref{sec:gen}).

The remaining lines have $P_K^2=0$. For a line $K$ from $v$ to $w$ with $v\in I_K$, let $K'$ be the other lines at $v$, which join $v$ to the vertices $v'$. We orient them towards $K$, so $P_{K'}$ is the sum of the outgoing momenta on the side of $v'$. Then
\begin{equation}
\begin{split}
P_K&=\sum_{i\ \text{at}\ v}\sigma_iq_i+\sum_{K'}P_{K'},\\
Y_v\cdot P_K&=\sum_{K'}Y_v\cdot P_{K'}=\sum_{K'}\big(Y_{v'}\cdot P_{K'}+2\beta_{K'}P_{K'}^2\big)=\sum_{K'}Y_{v'}\cdot P_{K'}
\end{split}
\end{equation}
by momentum conservation and eq.~\eqref{eq:landau}. The sum is empty at an outer vertex. Going inward gives $Y_v\cdot P_K=0$ on every line, so
\begin{equation}
\begin{split}
Y_w^2&=(Y_v+2\beta_K P_K)^2=Y_v^2+4\beta_K\,Y_v\cdot P_K=Y_v^2,\\
Y_v\cdot Y_w&=Y_v^2+2\beta_K\,Y_v\cdot P_K=Y_v^2 .
\end{split}
\end{equation}
At a real regular pinch the non-zero position differential implies $\sigma_i Y_v\cdot dq_i\ne0$ for some particle $i$ at $v$. Since $Y_v\cdot q_i=0$ and $q_i\cdot dq_i=0$, $Y_v$ is orthogonal to the null vector $q_i$ but is not proportional to it. Hence $Y_v^2>0$, so all vertices are spacelike by the equality of their squared norms. Thus adjacent circles touch at $z_K$ with $P_K\propto q(z_K)$, by eq.~\eqref{eq:touch}. The resulting tree of circles through the non-soft particles is a \emph{Landau network}.

A circle has three real parameters. Counting each incidence and tangency as an independent condition, a tree of $V$ circles through $n_{\rm on}=n-|S|$ points imposes
\begin{equation}
\underbrace{n_{\rm on}}_{\text{points}}+\underbrace{(V-1)}_{\text{touchings}}-\underbrace{3V}_{\text{circles}}=n_{\rm on}-2V-1
\end{equation}
conditions on the positions. A hypersurface then requires $n_{\rm on}=2V+2$ participating particles.

Let $n_v$ be the number of marked points (particles and touching points) on the circle $v$. Their null momenta add up to zero with non-zero coefficients,
\begin{equation}
\sum_{i\ \text{at}\ v}\sigma_iq_i+\sum_{K\ \text{at}\ v}(\pm P_K)=0 .
\end{equation}
Three real null vectors with zero sum are parallel, so $n_v\ge4$ for distinct marked points. On a hypersurface
\begin{equation}
\sum_vn_v=n_{\rm on}+2(V-1)=4V ,
\end{equation}
so $n_v=4$ on every circle. Appendix~\ref{app:proof} gives the count without assuming independence. The first networks are
\begin{center}
\begin{tabular}{@{}cccc@{}}
\toprule
$V$ & particles per circle & name & first $n$\\
\midrule
1 & $(4)$ & wall & 4\\
2 & $(3,3)$ & tangency & 6\\
3 & $(3,2,3)$ & chain & 8\\
4 & $(3,2,2,3)$, $(3,3,3;1)$ & four-circle networks & 10\\
\bottomrule
\end{tabular}
\end{center}
with any number of particles in $S$. In $(3,3,3;1)$ the circle through one particle touches the other three.

In Example~1, $S=\{s\}$ and $Y\cdot q_h=0$ for $h\neq s$, which has a solution $Y\neq0$ only if $D^{(s)}=0$. In Example~2, $S=\emptyset$ and
\begin{equation}
Y_L\propto X_{123},\qquad Y_R\propto X_{456},\qquad Y_R-Y_L=2\beta P_{123}\propto q(z_K) .
\end{equation}

\subsubsection{Defining functions}\label{sec:defn}
On a regular real branch we use a local defining function $D$ with $dD\ne0$ in section~\ref{sec:form}. With the other points fixed generically, varying one participating point gives a circle for a wall, and two circles or none for a tangency.

The wall through $H=\{i,j,k,l\}$ is $D_H\equiv D_{ijkl}=0$, eq.~\eqref{eq:pluecker}. For the circles $X_A,X_B$ through the triples $A$ and $B$, the Gram identity and $q_i\cdot q_j=-2|z_{ij}|^2$ give
\begin{equation}
X_A\cdot X_B=-\det(q_i\cdot q_j)_{i\in A,\,j\in B}=8\det\big(|z_{ij}|^2\big)_{i\in A,\,j\in B},
\end{equation}
and $X_A^2=16\,|z_{12}z_{23}z_{13}|^2$ for $A=\{1,2,3\}$. By eq.~\eqref{eq:touch} the circles touch when $(X_A\cdot X_B)^2=X_A^2X_B^2$, so for $B=\{4,5,6\}$ we define
\begin{equation}\label{eq:DLR}
\begin{split}
D_{A|B}&\equiv X_A^2X_B^2-(X_A\cdot X_B)^2\\
&=64\Big[4\,|z_{12}z_{23}z_{13}|^2\,|z_{45}z_{56}z_{46}|^2-\Big(\det\big(|z_{ij}|^2\big)_{i\in A,\,j\in B}\Big)^2\Big],
\end{split}
\end{equation}
and similarly for other triples. It is positive for crossing and negative for disjoint circles. A linear map $q_i\to\Lambda q_i$ only multiplies $D_H$ by $\det\Lambda$, while $D_{A|B}$ depends on the Minkowski metric.

The middle circle of the chain $(A|\{i,j\}|B)$ (figure~\ref{fig:networks}, right) passes through $z_i$ and $z_j$, so $X_M=t_1X_1+t_2X_2$ with $X_1,X_2$ a basis of the orthogonal complement of $\{q_i,q_j\}$. It touches the outer circles if
\begin{equation}
(X_M\cdot X_A)^2-X_M^2X_A^2=0,\qquad(X_M\cdot X_B)^2-X_M^2X_B^2=0 .
\end{equation}
Their resultant $D_{A|ij|B}$ tests for a common projective root. We select the real branch with distinct marks and use a reduced local equation.

Root a larger tree at $v$. For each mark take $(V_a,u_a)=(q_i,0)$ for a particle or $(\hat X_w,\pm1)$ for a neighbouring circle with unit normal $\hat X_w$. Work inwards from the leaves, solving the other three incidences and the unit constraint on each chosen real branch. Their linearization fixes the normal since at tangency $\hat X_w=\pm\hat X_v+c\,q(z_K)$ with $c\ne0$, and three distinct marked rays span $\hat X_v^\perp$. At $v$ we require $\hat X_v\cdot V_a=u_a$ and $\hat X_v^2=1$. For invertible $V_a\cdot V_b$ this is equivalent to the following determinant condition (otherwise check the original equations),
\begin{equation}
D=\det\begin{pmatrix}V_a\cdot V_b&u_a\\u_b&1\end{pmatrix}=0 .
\end{equation}

\subsubsection{Scattering in $\dS$}\label{sec:interp}
The same geometry appears in position space. At a regular pinch the active vertices lie on de Sitter slices of Minkowski space.

\begin{figure}[t]
\centering
\includegraphics[width=0.96\textwidth]{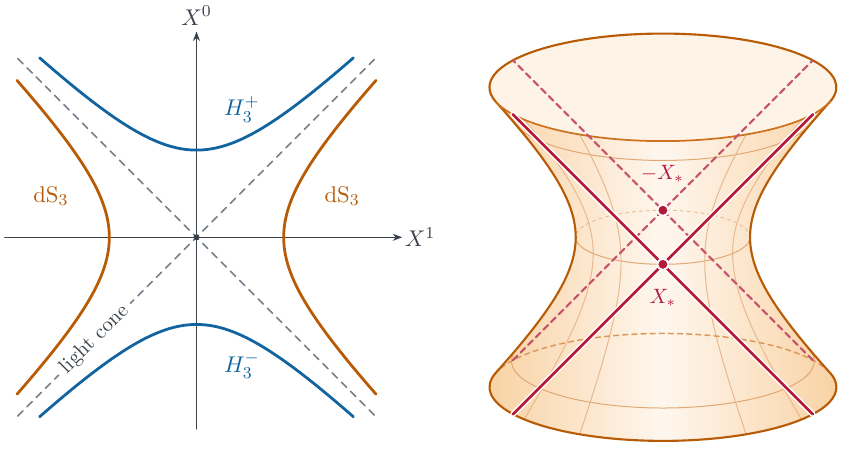}
\caption{Unit slices of Minkowski space. \emph{Left.} In the $(X^0,X^1)$ plane the light cone (dashed) separates $H_3^\pm$ (blue) from $\dS$ (orange). No wavefront $q_i\cdot X=0$ enters the timelike region. \emph{Right.} In a $(2+1)$-dimensional section the wavefronts $X^0=\pm X^1$ cut $\dS$ along null geodesics (red). These meet at $X_*$ on the near side (solid) and $-X_*$ on the far side (dashed). In four dimensions each wavefront cuts $\dS$ in a null hypersurface ruled by such geodesics. For particles on a celestial circle these hypersurfaces meet at the antipodal points $\pm X_*$.}
\label{fig:slices}
\end{figure}

\paragraph{Slices of Minkowski space.} The massless scalar conformal primary wavefunction is \cite{Pasterski:2016qvg,Pasterski:2017kqt}
\begin{equation}
\int_0^\infty d\omega\,\omega^{\Delta-1}e^{i\varepsilon\omega\,q\cdot X}=\frac{\Gamma(\Delta)}{(-i\varepsilon\,q\cdot X+0)^\Delta},
\end{equation}
singular on $q\cdot X=0$. For a unit contact vertex, $(2\pi)^4\delta^4(\sum_ip_i)=\int d^4X\,e^{iX\cdot\sum_ip_i}$ gives an integral over $X$. For $X^2\ne0$ the unit slices are \cite{deBoer:2003vf,Iacobacci:2022yjo,Furugori:2025xkl}
\begin{equation}
\hat X\equiv\frac{X}{\sqrt{|X^2|}},
\qquad
\hat X^2=
\begin{cases}
-1,& X^2<0 \quad (H_3^\pm),\\[4pt]
+1,& X^2>0 \quad (\dS).
\end{cases}
\end{equation}
At $\sum_i\Delta_i=4$, stripping the radial integral leaves the integral over oriented rays,
\begin{equation}\label{eq:leaves}
(2\pi)^4\tilde\cA_\varepsilon=\Big(\int_{H_3^+}+\int_{H_3^-}+\int_{\dS}\Big)d^3\hat X\,\prod_{i=1}^n\frac{\Gamma(\Delta_i)}{(-i\varepsilon_i\,q_i\cdot\hat X+0)^{\Delta_i}} ,
\end{equation}
with both sheets $H_3^\pm$ (figure~\ref{fig:slices}). At the light cone we define the spacelike term by subtracting the timelike sheets from the full ray integral and continuing in the weights.

\paragraph{Hyperbolic part.} The future and past sheets $H_3^\eta$, with $\eta=+1$ and $-1$ respectively, have Poincar\'e coordinates $y>0$, $w\in\mathbb C$,
\begin{equation}\label{eq:Hcoords}
\hat X_\eta=\frac{\eta}{2y}\big(1+y^2+|w|^2,\ w+\bar w,\ -i(w-\bar w),\ 1-y^2-|w|^2\big).
\end{equation}
Each sheet has the metric of Euclidean AdS$_3$ of unit radius. In these coordinates
\begin{equation}
ds^2_{H_3}=\frac{dy^2+dw\,d\bar w}{y^2},\qquad
-\eta\,q_i\cdot\hat X_\eta=\frac{y^2+|w-z_i|^2}{y}>0 .
\end{equation}
Thus $q_i\cdot\hat X_\eta$ has a fixed sign throughout the integration region. The contribution of $H_3^\eta$ to eq.~\eqref{eq:leaves} is
\begin{equation}\label{eq:Hcontact}
\mathcal H_\eta=e^{-\frac{i\pi\eta}{2}\sum_i\varepsilon_i\Delta_i}
\Big(\prod_i\Gamma(\Delta_i)\Big)
\int_0^\infty\!\frac{dy}{y^3}\int_{\mathbb C}\!d^2w\,
\prod_i\left(\frac{y}{y^2+|w-z_i|^2}\right)^{\!\Delta_i}.
\end{equation}
The factors in the integrand are scalar bulk-to-boundary propagators. Integrating their product over the common bulk point $(y,w)$ gives the Euclidean AdS$_3$ contact Witten diagram.

To see its analyticity, combine the denominators with Feynman parameters $\alpha_i\ge0$, $\sum_i\alpha_i=1$. Completing the square gives $y^2+|w-\sum_i\alpha_i z_i|^2+F$, where $F=\sum_{i<j}\alpha_i\alpha_j|z_{ij}|^2$. Since $\sum_i\Delta_i=4$, integration over $w$ and $y$ gives
\begin{equation}\label{eq:Hparam}
\mathcal H_\eta=\frac{\pi}{2}\,e^{-\frac{i\pi\eta}{2}\sum_i\varepsilon_i\Delta_i}
\int_{\alpha_i\ge0}\!\delta\Big(1-\sum_i\alpha_i\Big)
\frac{\prod_i d\alpha_i\,\alpha_i^{\Delta_i-1}}{F^2}.
\end{equation}
For distinct points $F$ vanishes only at the vertices of the simplex. Near $\alpha_i=1$, $F$ is of order $t=1-\alpha_i$, so the radial measure scales as $t^{1-\Delta_i}dt$. The integral converges for $0<\mathrm{Re}\,\Delta_i<2$. Small displacements of the points change each $|z_{ij}|^2$ by a small fraction, hence also $F$, uniformly in the interior of the simplex. We can therefore expand $F^{-2}$ and integrate term by term. This proves real analyticity, which extends to generic weights by meromorphic continuation.

\paragraph{De Sitter part.} The walls of the contact amplitude therefore come entirely from the $\dS$ integral. Here $q_i\cdot\hat X$ can change sign. In global coordinates $\hat X=(\sinh t,\cosh t\,\hat n)$ with $\hat n\in S^2$, write $q_i=q_i^0(1,\hat n_i)$. Then
\begin{equation}\label{eq:dSglobal}
ds^2_{\dS}=-dt^2+\cosh^2t\,d\Omega_2^2,\qquad
q_i\cdot\hat X=q_i^0\cosh t\,(\hat n_i\cdot\hat n-\tanh t).
\end{equation}
At fixed $t$ the wavefront $q_i\cdot\hat X=0$ is a circle on the spatial sphere. Through each point $\hat X_0$ of this wavefront runs the null geodesic $\hat X_0+\lambda q_i$, which stays on both the wavefront and $\dS$ (figure~\ref{fig:slices}).

The spacelike contribution to eq.~\eqref{eq:leaves} is
\begin{equation}\label{eq:dSmodes}
\mathcal I_{\dS}=\int_{-\infty}^\infty\!dt\,\cosh^2t\int_{S^2}\!d\Omega_2\,\prod_i g_i(\hat X),
\qquad
g_i(\hat X)=\frac{\Gamma(\Delta_i)}{(-i\varepsilon_i\,q_i\cdot\hat X+0)^{\Delta_i}} .
\end{equation}
Each $g_i$ solves $\Box_{\dS}g_i=\Delta_i(2-\Delta_i)g_i$. Indeed, $r^{-\Delta_i}g_i(\hat X)$ solves the massless wave equation in Minkowski space, where $X=r\hat X$ and $\Box=r^{-3}\partial_r(r^3\partial_r)+r^{-2}\Box_{\dS}$. Thus the modes have $m_i^2=\Delta_i(2-\Delta_i)$ and opposite prescriptions for incoming and outgoing particles. The integral has the form of a de Sitter scattering matrix element \cite{Spradlin:2001nb,Marolf:2012kh}, up to the normalization of the states.

We can now see how a wall arises in the bulk. The first three wavefronts meet at two antipodal points. At one of them we have
\[
X_*=\frac{X_{123}}{\sqrt{X_{123}^2}},\qquad
q_4\cdot X_*=\frac{D_{1234}}{\sqrt{X_{123}^2}} .
\]
Thus the fourth wavefront passes through both points precisely on the wall $D_{1234}=0$. At either point the four $q_i$ are tangent to $\dS$. To deform the contour away from all four wavefronts, we need an imaginary displacement $\hat X\to\hat X+iv$ with $v$ tangent to $\dS$. The prescriptions in eq.~\eqref{eq:dSmodes} require $\varepsilon_i q_i\cdot v>0$ for each $i$. By the separating hyperplane theorem such a $v$ fails to exist precisely when
\begin{equation}\label{eq:dSpin}
\sum_{i=1}^4\varepsilon_i\omega_i q_i=0,\qquad \omega_i>0 .
\end{equation}
Here any non-trivial relation with non-negative coefficients has strictly positive coefficients since any three $q_i$ are independent. Thus the pinch condition is momentum conservation for the four particles on the circle. Their signs must alternate (section~\ref{sec:presence}).

For an isolated regular pinch at generic weights we can also read off the wall exponent. Near $X_*$ the three functions $u_a=q_a\cdot\hat X$, $a=1,2,3$, are local coordinates. Set $D=D_{1234}$ and keep the other wavefronts away from $X_*$. Since $q_4\cdot X_*$ is proportional to $D$, the rescaling $u_a=|D|\,v_a$ extracts a factor $|D|$ from all four arguments $q_i\cdot\hat X$. The measure contributes $|D|^3$ and each mode contributes $|D|^{-\Delta_i}$. Since $\sum_i\Delta_i=4$, the resulting power is
\[
e=3-\sum_{i=1}^4\Delta_i=\sum_{s\in S}\Delta_s-1 ,
\]
in agreement with eq.~\eqref{eq:main} for a contact interaction.

\paragraph{Equal $i0$ prescriptions.} Sleight and Taronna use $(-2X\cdot Q_i+i0)^{-\Delta_i}$ for all insertions \cite{Sleight:2023ojm,Iacobacci:2024nhw}. If all $Q_i$ are future directed, a future timelike imaginary shift avoids every wavefront. A past insertion $Q_i=-q_i$ reverses the prescription relative to $q_i\cdot X=0$, allowing walls with insertions on both spheres.

\paragraph{Tree diagrams.} Up to constants and numerators the formal Fourier kernel at unit powers gives
\begin{equation}\label{eq:pos}
\int\prod_vd^4Y_v\;\prod_v\prod_{i\in v}(-q_i\cdot Y_v-i\varepsilon_i0)^{-\Delta_i}\prod_{K:\,v\to w}\frac{1}{(Y_v-Y_w)^2+i0},
\end{equation}
where $i\in v$ labels the particles at $Y_v$. Products inherit the common prescription of section~\ref{sec:definition}, with line powers $a_K-2$ in position space. Away from the cone write $Y_v=r_v\hat Y_v$.

For two vertices on $\dS$ whose scales have ratio $t$, the $t$ integral of the propagator near $t=1$ is
\begin{equation}\label{eq:slice}
\begin{split}
\int\frac{dt}{1+t^2-2t\,\hat Y_v\cdot\hat Y_w+i0}&\simeq\int\frac{dt}{(t-1)^2+2(1-\hat Y_v\cdot\hat Y_w)+i0}\\
&\simeq\frac{\pi}{\sqrt{2(1-\hat Y_v\cdot\hat Y_w)+i0}},
\end{split}
\end{equation}
which is singular only at null separation. If $\hat Y_v$ lies on $H_3$ and $\hat Y_w$ on $\dS$,
\begin{equation}
(\hat Y_v-t\,\hat Y_w)^2=t^2-2t\,\hat Y_v\cdot\hat Y_w-1
\end{equation}
has discriminant $4[(\hat Y_v\cdot\hat Y_w)^2+1]>0$, so the two roots cannot pinch the relative scale. For two hyperbolic vertices a double root at $t>0$ requires $\hat Y_v=\hat Y_w$. At a regular pinch with finite non-zero vertices and non-zero active momenta,
\begin{equation}
\hat Y_v^2=1,\qquad q_i\cdot\hat Y_v=0\ \ (i\in v,\ i\notin S),\qquad \hat Y_v\cdot\hat Y_w=1\ \ (K\ \text{from}\ v\ \text{to}\ w,\ \text{on shell}).
\end{equation}
For positive active $\beta_K$ (section~\ref{sec:presence}) this is classical scattering in $\dS$ in the Coleman--Norton sense. In Example~2 the vertices lie at $X_A,X_B$ up to normalization. Vertices carrying only soft particles need not be fixed. Their contributions enter the jointly regulated multi-soft factor.

This interpretation concerns spacelike vertices and does not assign $Y_v=0$ to $\dS$.

For four-point scalar contact and exchange diagrams, Moschella, Sleight and Taronna found light-ray blocks in addition to ordinary conformal blocks \cite{Moschella:2026ovn}. These arise from the de Sitter region with one incoming and one outgoing particle per OPE pair. At regular physical pinches the active circle vertices lie on $\dS$ and the signs alternate on each circle.

\subsection{Completeness}\label{sec:compl}

For $n\ge5$ we show that \emph{every generic real singular hypersurface of a tree integral at non-coincident points lies on a Landau network}. This includes boundary pinches and singular points of $s_K=0$ beyond the finite equations \eqref{eq:landau}.

We reduce to multiparticle propagators and apply the bound of Kashiwara and Kawai \cite{kashiwara1979holonomic} to the meromorphic family of section~\ref{sec:definition}. Hypergeometric functions and Euler characteristics give independent checks.

\subsubsection{Reduction to seed integrals}\label{sec:seeds}
A monomial in $N$ only shifts the weights,
\begin{equation}
\prod_i|\sigma_i|^{\Delta_i-1}\,\prod_i\sigma_i^{\zeta_i}=\prod_i\varepsilon_i^{\zeta_i}\,|\sigma_i|^{\Delta_i+\zeta_i-1} .
\end{equation}
With the square-root phases fixed in each channel, spinor brackets give half-integer shifts and coefficients singular only at coincident points,
\begin{equation}
\langle ij\rangle\propto\sqrt{\sigma_i\sigma_j}\,z_{ij},\qquad[ij]\propto\sqrt{\sigma_i\sigma_j}\,\zb_{ij} .
\end{equation}
A two-particle propagator is a monomial too,
\begin{equation}
s_{ij}=-2\sigma_i\sigma_j\,q_i\cdot q_j=4\sigma_i\sigma_j|z_{ij}|^2 .
\end{equation}
Only the multiparticle lines $K$ remain, with at least three particles on each side,
\begin{equation}\label{eq:seedsum}
\tilde\cA_\varepsilon=\sum_\zeta R_\zeta(z,\zb)\;\mathcal I_\varepsilon(\Delta+\zeta),\qquad
\mathcal I_\varepsilon(\Delta)=\int_{C_\varepsilon}d\mu\,\prod_i|\sigma_i|^{\Delta_i-1}\prod_K\frac{1}{s_K+i0},
\end{equation}
where $R_\zeta$ are rational, regular at separated points, and include spinor phases. We call $\mathcal I_\varepsilon$ a \emph{seed integral}, a \emph{contact seed} for no remaining lines (Example~1) and a \emph{one-propagator seed} for one (Example~2). The prescribed coefficient is taken after summation, since individual seeds can have poles. For $n\le5$ only contact seeds occur.

With independent polynomial coefficients the integrals are of GKZ ($A$-hypergeometric) type \cite{Gelfand:1990bua}.

\subsubsection{Proof for all trees}\label{sec:gen}
When energies and internal momenta vanish together, $y$ and $\beta_K$ can diverge. We derive the limiting equations that constrain the singular hypersurfaces.

\paragraph{Integrand.} For $r>0$ multiparticle propagators we use Feynman parameters,
\begin{equation}\label{eq:feyn}
\prod_K\frac1{s_K+i0}=\Gamma(r)\int_{\alpha_K\ge0}d\mu(\alpha)\,\frac1{(\Psi+i0)^{r}},\qquad\Psi=\sum_K\alpha_K s_K,
\end{equation}
with $\sum_K\alpha_K=1$. For powers $a_K$ replace $r$ by $\sum_Ka_K$ and include $\prod_K[\alpha_K^{a_K-1}/\Gamma(a_K)]$ in the measure. Start with $\mathrm{Re}\,a_K>0$, $A=\sum_K\mathrm{Re}\,a_K<1$ and large external weights. Work locally in energies and positions on a bounded shell about unit scale. For each split one side has two non-zero momenta whose variations solve conservation. Three energies on the other side then give $P_K^2=-u^2+v^2+w^2+c$ after translation and a linear change of variables. Polar integration in $v,w$ bounds the integral of $|P_K^2|^{-A}$ uniformly in $c$. H\"older's inequality controls the product. Rescaling $\alpha_K$ projectively by $|s_K|^{-1}$ leaves the same absolute bound times a finite Dirichlet average of $|\sum_K\alpha_K\,\mathrm{sgn}(s_K)|^{-A}$. For $\alpha_1\lesssim\dots\lesssim\alpha_r$ take
\begin{equation}\label{eq:tk}
t_k=\frac{\alpha_k}{\alpha_{k+1}}\quad(k<r),\qquad\text{so}\quad\alpha_K=t_K\,t_{K+1}\cdots t_{r-1}\quad\text{at }\alpha_r=1 .
\end{equation}
These overlapping charts resolve the simplex faces without a boundary at $t_k=1$. The measure contains $\prod_{k<r}(t_k)_+^{\sum_{K\le k}a_K-1}$ and the $i0$ rescales positively. Up to analytic factors the integrand is a sum of terms
\begin{equation}
\delta^4(Q\sigma)\,\prod_j(f_j\pm i0)^{\lambda_j},\qquad f_j\in\{\sigma_i,\,t_k,\,\Psi\},
\end{equation}
since one-sided powers are meromorphic combinations of the two boundary values. For contact seeds omit the $t_k$ and $\Psi$ factors. We work at generic powers and continue the recombined distribution, whose support in the integration variables is compact at $\sum_i\varepsilon_i\sigma_i=1$.

\paragraph{Bound of Kashiwara and Kawai.} The analytic wavefront set records singular positions and directions $\xi$. At a simple zero, $(f+i0)^\lambda$ has direction $df$ for $\lambda\notin\{0,1,\ldots\}$. Theorem~18 of ref.~\cite{kashiwara1979holonomic} bounds the directions of
\begin{equation}
\prod_j\delta(\varphi_j)\prod_j(f_j+i0)^{\lambda_j}
\end{equation}
for real-analytic functions with independent $d\varphi_j$ and non-zero germs $f_j$ on $\varphi=0$. For characteristic varieties see \cite{kashiwara1979characteristic,ginsburg1986characteristic}. After clearing poles there are no exponent components. \emph{On the constraint surface every singular direction is a limit of}
\begin{equation}\label{eq:KK}
\sum_jc_j\,\frac{df_j}{f_j},\qquad c_j\to0,
\end{equation}
\emph{along complex points on the surface with all $f_j\ne0$ and a real limit.} The $c_j$ may be complex. In ambient coordinates add $\sum_j u_j\,d\varphi_j$ with arbitrary $u_j$ before taking the limit. Finite $c_j/f_j$ recover ordinary stationarity. We use only the complex bound, retained in the note added in proof of ref.~\cite{kashiwara1979holonomic}.

\paragraph{Application.} Even on energy faces the differential of $Q\sigma$ in energies and positions has full rank. At least four energies are non-zero, and two distinct hard null momenta vary in hyperplanes spanning spacetime. Radial variation fixes the scale independently. Each $\sigma_i$ can vary. For $r>0$ the quadratic forms above ensure that $\Psi$ is a non-zero germ. With both delta functions included, projection is proper on the recombined support. A non-zero singular covector after projection must lift to one with vanishing components along the integration variables \cite[example~5.4.12]{Schultka:2019microlocal}. By Cauchy integration the joint bound extends to the prescribed Laurent coefficients.

\paragraph{Components.} In ambient coordinates eq.~\eqref{eq:KK} gives
\begin{equation}\label{eq:covector}
y\cdot d(Q\sigma)+\sum_ic_{\sigma_i}\frac{d\sigma_i}{\sigma_i}+\sum_kc_{t_k}\frac{dt_k}{t_k}+\kappa\,d\Psi,\qquad\kappa=\frac{c_\Psi}{\Psi},
\end{equation}
with arbitrary $y$. The scale constraint adds $\mu\,d(\sum_i\varepsilon_i\sigma_i)$. Radial contraction gives $\sum_i c_{\sigma_i}+2c_\Psi+\mu\to0$, hence $\mu\to0$. For $r>0$ set $\beta_K=\kappa\alpha_K$ and define $Y_v$ as in section~\ref{sec:cand}. The $\sigma_i$ and $t_k$ components multiplied by $\sigma_i$ and $t_k$ give
\begin{equation}
\sigma_i\,Y_v\cdot q_i+c_{\sigma_i}\to0,\qquad\sum_{K=1}^k\beta_K s_K+c_{t_k}\to0\quad(k<r),
\end{equation}
since $t_k\partial_{t_k}\alpha_K=\alpha_K$ for $K\le k$ and zero otherwise. The full sum is $\kappa\Psi=c_\Psi$, so each $\beta_K s_K\to0$. Thus along a sequence with exact momentum conservation, $\sigma_i\ne0$ and $Y_w-Y_v=2\beta_K P_K$,
\begin{equation}\label{eq:limits}
\sigma_i\,Y_v\!\cdot\!q_i\to0,\qquad\beta_K P_K^2\to0,\qquad\xi_i=\sigma_i\,Y_v\!\cdot\!\partial_{z_i}q_i\to\text{finite, not all zero},
\end{equation}
and likewise for $\zb_i$. For $\kappa=0$ all $Y_v$ coincide. Otherwise the limiting point in the resolved simplex gives
\begin{equation}\label{eq:ratios}
\frac{\beta_K}{\beta_{K'}}=\frac{\alpha_K}{\alpha_{K'}}\;\to\;\text{a limit in }[0,\infty].
\end{equation}
Here $\infty$ denotes divergence in modulus. Energies and momenta can vanish while $Y_v$ and $\beta_K$ diverge. Only for comparable non-zero multipliers does the common $i0$ imply a strictly positive limiting ratio.

\paragraph{Solutions.} The angular momenta
\begin{equation}\label{eq:Ldef}
L_i=Y_v\wedge\sigma_iq_i,\qquad L_K=Y_v\wedge P_K=Y_w\wedge P_K
\end{equation}
have finite limits by eq.~\eqref{eq:limits} and conservation. Appendix~\ref{app:proof} reduces the tree to circles joined at points. At a generic real hypersurface each circle has four marks. At a joint either
\begin{itemize}
\item two circles touch, or
\item three circles meet at $z_0$ with distinct tangents.
\end{itemize}
The first case gives a Landau network. A triple joint first becomes a candidate at $n=9$ for $1/(s_{123}s_{456}s_{789})$, with circles $(123)$, $(456)$, $(789)$ meeting at $z_0$.

\paragraph{Common points of three circles.} In this example write $P_a=p_aq(z_0)$ for the three outgoing sums, with $p_a\ne0$ and $\sum_ap_a=0$. Then $s_a=-P_a^2$ obey
\begin{equation}
\sum_a\frac{1}{p_a}\,ds_a=-2\,q(z_0)\cdot d\Big(\sum_aP_a\Big)=0 .
\end{equation}
This is the only relation. Each triple spans the hyperplane orthogonal to its circle normal, containing $q(z_0)$. We can prescribe $q(z_0)\cdot\delta P_a$ with zero sum, since the distinct tangents span the transverse plane and the remaining component along $q(z_0)$ is free. A radial shift restores the scale. Thus $\beta_a\propto1/p_a$ have mixed signs. For real $m$ with $m\cdot q(z_0)=1$ take
\begin{equation}
\delta P_a=-i\,p_a\,m+(\text{terms orthogonal to }q(z_0)),\qquad\sum_a\delta P_a=0 .
\end{equation}
To first order
\begin{equation}
\mathrm{Im}\,s_a=-2\,p_a\,q(z_0)\cdot\mathrm{Im}\,\delta P_a=2p_a^2>0
\end{equation}
for all three lines. This deformation assumes non-zero energies. Appendix~\ref{app:proof} excludes triple joints also in singular limits. Thus \emph{at separated points every generic real singular hypersurface of the tree integral or its prescribed Laurent coefficients requires a Landau network.}

\subsubsection{Contact amplitudes}\label{sec:gr}
The contact seed has a simple covariance law. For $\mathcal M=1$, $\sum_i\Delta_i=4$, $\Lambda\in GL(4,\mathbb R)$ and $t_i>0$, rescaling $\sigma_i$ in eq.~\eqref{eq:A} gives
\begin{equation}\label{eq:grcov}
\tilde\cA_\varepsilon\big(\Lambda\,Q\,\mathrm{diag}(t_1,\dots,t_n)\big)=|\det\Lambda|^{-1}\prod_{i=1}^nt_i^{-\Delta_i}\;\tilde\cA_\varepsilon(Q).
\end{equation}
For rank four this defines a covariant section on $\mathrm{Gr}(4,n)$, with the displayed determinant factor under changes of row basis. Under a Lorentz transformation
\begin{equation}
z_i\to\frac{az_i+b}{cz_i+d},\qquad q_i\to|cz_i+d|^{-2}\,\Lambda q_i,\qquad\Lambda\in SO(1,3)\subset GL(4),
\end{equation}
and eq.~\eqref{eq:grcov} gives the factor $\prod_i|cz_i+d|^{2\Delta_i}$ of a conformal correlator. The Plücker coordinates of $Q$ are $\langle ijkl\rangle=D_{ijkl}$, and the walls \eqref{eq:pluecker} are their zeros.

A channel is open if momentum conservation has a solution with the signs $\varepsilon_i$ of the $\sigma_i$. This depends only on the signs of the minors $D_{ijkl}$, so the set of open channels changes only at walls. Ref.~\cite{Mizera:2022sln} describes this set in terms of the positions on the sphere.

With $\delta^4(Q\sigma)=\int\frac{d^4x}{(2\pi)^4}\,e^{ix\cdot Q\sigma}$ and
\begin{equation}
\int_0^\infty d\omega\,\omega^{\Delta-1}e^{i\varepsilon\omega\,q\cdot x}=\Gamma(\Delta)\,(-i\varepsilon\,q\cdot x+0)^{-\Delta},
\end{equation}
stripping the scale integral at $\sum_i\Delta_i=4$ leaves an integral over oriented rays,
\begin{equation}\label{eq:AG}
\mathcal I_\varepsilon^{\rm contact}(\Delta)\propto\int\langle x\,d^3x\rangle\prod_{i=1}^n\big(-i\varepsilon_i\,q_i\cdot x+0\big)^{-\Delta_i},\qquad\sum_i\Delta_i=4,
\end{equation}
where $\langle x\,d^3x\rangle=\epsilon_{abcd}x^adx^bdx^cdx^d$. This is an Aomoto--Gelfand hypergeometric integral on $\mathrm{Gr}(4,n)$, studied for celestial MHV amplitudes in refs.~\cite{Schreiber:2017jsr,Hu:2021lrx}. Ref.~\cite{Hu:2021lrx} uses the dual form on $\mathrm{Gr}(n-4,n)$. Ref.~\cite{Schreiber:2017jsr} also wrote split-helicity NMHV amplitudes as $A$-hypergeometric functions.

In the dual form the hyperplanes are $\sigma_i=0$ in $\PP(\ker Q)\cong\PP^{n-5}$. For a generic arrangement and fixed non-resonant weights the Aomoto--Gelfand system has rank \cite{Aomoto:2011ggg,gelfand1986general,Goto:2016pfaffian}
\begin{equation}
\binom{n-2}{3}=1,4,10,20\qquad(n=5,6,7,8).
\end{equation}
The system is non-singular wherever the arrangement is generic \cite{Goto:2016pfaffian,Fevola:2024acq}. For $|H|=4$ write $Q_H=(q_h)_{h\in H}$. The $n-4$ hyperplanes with $i\notin H$ meet precisely on the wall \eqref{eq:pluecker},
\begin{equation}
Q_H\sigma_H=0\quad\text{for some }\sigma_H\ne0\qquad\Longleftrightarrow\qquad D_H=\det Q_H=0 .
\end{equation}
The Parke--Taylor \cite{Parke:1986gb} and Hodges \cite{Hodges:2012ym} formulas have only two-particle poles, so MHV amplitudes reduce to contact seeds. Thus \emph{contact and MHV amplitudes are real-analytic at separated points away from walls} (Example~1 for $n=5$).

\subsubsection{Exact checks}\label{sec:checks}
At generic exponents the Euler characteristic tests candidate singular loci of complexified seeds \cite{Fevola:2023fzn,Fevola:2024acq,Telen:2024sep}. With one propagator at any $n$, the separated real candidates are walls and tangencies. For seven seeds with at most two propagators and $n\le8$, every factor observed on complexified one-parameter slices modulo $32003$ matched at least one candidate locus (cf.~\cite{Chestnov:2026mpo}). These checks (ancillary files) decide neither physical pinches nor triple joints at $n\ge9$.

\subsection{Behaviour near the Landau networks}\label{sec:form}
We expand eq.~\eqref{eq:A} near an isolated pinch, assuming the joint rescaled integral is regular at $a_K=1$. At a pole we take the prescribed Laurent coefficient of the full expression at $\sum_i\omega_i=1$. Expanding the regulated power of $|D|$ can then produce logarithms even for non-integer $e$.
\par For $S\ne\varnothing$ isolation excludes interior pinches over $D=0$, including limiting solutions. Split the compact energy section by propagator signs and continue along a line from absolute convergence. If the prescribed line misses this domain, clear local poles and interpolate the Taylor coefficients from lines reaching it. This gives convergent one-sided expansions in powers and logarithms at generic points \cite[Theorem~2.19 and Proposition~4.7]{Cluckers:2023mellin}. Insert $\theta(\pm D)|D|^\lambda$ before integrating. At $\lambda=-k-1$, $k=0,1,\ldots$, smooth projection in the interior relates the residues by $(-1)^k$. Their signed difference and all higher pole coefficients are supported on the energy boundary. After clearing poles the distributions have bounded order on compact parameter sets. For large $\mathrm{Re}\,u$, the shift $\Delta_i\to\Delta_i+u$ annihilates them since $(\prod_i\omega_i)^u$ vanishes to higher order on every face. On each resolved divisor only the weights of vanishing energies enter the pole condition. Since $\sum_i\omega_i=1$, at least one weight is absent, so moving poles vary even at fixed total weight. Continuing the fixed pole coefficients to $u=0$ at generic weights gives the common Taylor series in eq.~\eqref{eq:main}.
\subsubsection{Exponent}\label{sec:exp}
\paragraph{Walls.} Let $H$ be the four particles on the circle, $m\in H$ one of them, $X_H$ the circle through the other three, and
\begin{equation}
D_H=X_H\cdot q_m,\qquad\gamma_s=X_H\cdot q_s\quad(s\in S),
\end{equation}
where the sign of $\gamma_s$ specifies the side of the circle containing $z_s$. Contracting $\sum_i\sigma_iq_i=0$ with $X_H$ gives
\begin{equation}\label{eq:wallid}
\sum_{s\in S}\gamma_s\sigma_s=-D_H\sigma_m .
\end{equation}
At the \emph{pinch point} $\sigma_H\in\PP(\ker Q)$ only the particles of $H$ carry energy, with $\sigma_h\propto u_h$ and
\begin{equation}
\sum_{h\in H}u_hq_h=0,\qquad u_m=1 .
\end{equation}
The term $|D_H|^e$ comes from the neighbourhood of $\sigma_H$. There the off-circle energies, subject to eq.~\eqref{eq:wallid}, are coordinates of $\PP(\ker Q)\cong\PP^{|S|-1}$. The region $\omega_s\sim|D_H|$ probes the \emph{simultaneous} soft limit,
\begin{equation}\label{eq:multisoft}
\mathcal M\;\longrightarrow\;\mathcal M_H\,\mathcal S(\sigma_S),\qquad\mathcal S(\lambda\sigma_S)=\lambda^{d_S}\,\mathcal S(\sigma_S)\quad(\lambda>0),
\end{equation}
with $\mathcal M_H$ the hard amplitude and $\mathcal S$ the leading multi-soft factor. If their product vanishes identically, use the first non-zero homogeneous term of the full expansion and its degree $d_S$. Its power contributes only if the integrated coefficient survives. With $\sigma_s=\varepsilon_s|D_H|\tau_s$, $\tau_s>0$,
\begin{equation}\label{eq:rescale}
\begin{split}
\prod_{s\in S}d\omega_s\,\omega_s^{\Delta_s-1}&=|D_H|^{\sum_S\Delta_s}\prod_{s\in S}d\tau_s\,\tau_s^{\Delta_s-1},\qquad
\mathcal S(\sigma_S)=|D_H|^{d_S}\,\mathcal S(\varepsilon\tau),\\
\delta\Big(\sum_s\gamma_s\sigma_s+D_H\sigma_m\Big)&=|D_H|^{-1}\,\delta\Big(\sum_s\varepsilon_s\gamma_s\tau_s+\sgn(D_H)\,\sigma_m\Big),
\end{split}
\end{equation}
so
\begin{equation}
\int\prod_{s\in S}d\omega_s\,\omega_s^{\Delta_s-1}\,\mathcal S(\sigma_S)\,\delta\Big(\sum_s\gamma_s\sigma_s+D_H\sigma_m\Big)\propto|D_H|^{\sum_S\Delta_s+d_S-1},
\end{equation}
which is eq.~\eqref{eq:main} with $V=1$.

For a constant contact interaction $d_S=0$. If each soft particle is emitted separately through a scalar cubic vertex, summing the orderings on each hard line gives $\mathcal S=\prod_s\mathcal S_s$ and $d_S=-|S|$. For MHV gluons and gravitons with $\mathcal M_H\neq0$, $\mathcal S$ is a sum of monomials of degree $-1$ in each soft energy. Soft interactions can lower $d_S$. For three soft scalars emitted through $1/s_{123}$ from a contact vertex, each single-soft degree is zero but $d_S=-2$, giving $e=\Delta_1+\Delta_2+\Delta_3-3$ at a wall of the others.

\paragraph{Larger Landau networks.} For $V\ge2$ and no soft particles there are $n-5=2V-3$ energy variables and $V-1$ on-shell denominators with $V-2$ Feynman parameters. At an isolated regular pinch analytic Morse coordinates bring the combined denominator to $D$ plus a non-degenerate quadratic form in these $3V-5$ variables $x$, up to an analytic unit (section~\ref{sec:coef}). Only even moments of the analytic density contribute locally. Rescaling $x\to|D|^{1/2}x$ gives the degree of the non-analytic part, up to logarithms,
\begin{equation}
\int\frac{d^{3V-5}x}{(D+\tfrac12 x^T\mathcal Hx+i0)^{V-1}}\;\propto\;|D|^{\frac{3V-5}2-(V-1)}=|D|^{\frac{V-3}2} .
\end{equation}
This is $|D|^{-1/2}$ for a tangency and a logarithm for a chain (figure~\ref{fig:networks}, right). Soft particles have energies of order $|D|$ and contribute
\begin{equation}
\int_{\omega_s\lesssim|D|}\prod_{s\in S}d\omega_s\,\omega_s^{\Delta_s-1}\;\mathcal S(\sigma_S)\propto|D|^{\sum_S\Delta_s+d_S} .
\end{equation}
Adding degrees gives the candidate $e$ in eq.~\eqref{eq:main}. Here $\mathcal S$ and $d_S$ refer to the first non-zero soft term of the residue at the $V-1$ on-shell propagators. A zero at the saddle alone can require higher transverse moments of the density. To obtain the coefficients below we retain the constant factors in these expansions (see appendix~\ref{app:coef} for details).

\subsubsection{Coefficients}\label{sec:coef}
\paragraph{Walls.} Let $H\setminus m=\{a,b,c\}$. Since $X_H\cdot v=\det(q_a,q_b,q_c,v)$, the integrals over these three energies have unit Jacobian,
\begin{equation}
\int d\sigma_a\,d\sigma_b\,d\sigma_c\;\delta^4(Q\sigma)=\delta\Big(\sum_{s\in S}\gamma_s\sigma_s+D_H\sigma_m\Big).
\end{equation}
At $\sigma_m=\varepsilon_m$ eq.~\eqref{eq:rescale} then gives
\begin{equation}\label{eq:cwallgen}
c^\pm_\varepsilon=\mathcal F_H(\varepsilon_mu)\int_{\mathbb R_+^S}\prod_{s\in S}d\tau_s\,\tau_s^{\Delta_s-1}\;\mathcal S(\varepsilon\tau)\;\delta\Big(\sum_s\varepsilon_s\gamma_s\tau_s\pm\varepsilon_m\Big),
\end{equation}
with $\pm=\sgn D_H$ and $\mathcal F_H=\prod_{h\in H}|\sigma_h|^{\Delta_h-1}\mathcal M_H$. If $\mathcal M_H\mathcal S$ vanishes identically in the hard kinematics, we replace the entire product in the integrand by the first non-zero homogeneous term of the full amplitude, as explained after eq.~\eqref{eq:multisoft}. The hard Mellin factors are unchanged. We continue the full rescaled integral with the prescription of section~\ref{sec:definition}, retaining the boundary values of soft denominators. Large $\tau_s$ can contribute to the analytic background and, from eight points on, to eq.~\eqref{eq:collterm}.

For a monomial $\mathcal S(\varepsilon\tau)=\mathcal S(\varepsilon)\prod_s\tau_s^{d_s}$ the integral is a product of Gamma functions (appendix~\ref{app:coef}). Let $S_-=\{s:\varepsilon_m\varepsilon_s\gamma_sD_H<0\}$, $b_S=\sum_Sb_s$ and $b_{S_-}=\sum_{S_-}b_s$. Then
\begin{equation}\label{eq:cwall}
c^\pm_\varepsilon=\frac{\sin(\pi b_{S_-})}{\pi}\,\Gamma(1-b_S)\;\mathcal F_H(\varepsilon_mu)\,\mathcal S(\varepsilon)\prod_{s\in S}\frac{\Gamma(b_s)}{|\gamma_s|^{b_s}} .
\end{equation}
For one off-circle particle,
\begin{equation}
\frac{\sin(\pi b_{S_-})}{\pi}\,\Gamma(1-b_S)=\begin{cases}1/\Gamma(b_S),&S_-=S,\\0,&S_-=\emptyset,\end{cases}
\end{equation}
as in Example~1. Monomials of equal degree give a sum of terms \eqref{eq:cwall} with the same $b_S$, combined before removing the regulator. If $\mathcal S$ has multi-particle denominators, as for two colour-adjacent gluons of opposite helicity \cite{Volovich:2015yoa,Klose:2015xoa}, we use the integral \eqref{eq:cwallgen}.

\paragraph{Tangencies.} In Example~2 let $A=\{1,2,3\}$ and $B=\{4,5,6\}$. In eq.~\eqref{eq:sw}
\begin{equation}
g=P_1^2,\qquad g\eta\,D_{A|B}=(P_0\cdot P_1)^2-P_0^2P_1^2 .
\end{equation}
The plane of $P_0,P_1$ is the orthogonal complement of $X_A,X_B$, whose Gram determinant is $D_{A|B}$. With $k_0,k_1$ orthonormal,
\begin{equation}
P_0^2P_1^2-(P_0\cdot P_1)^2=-\frac{D_{A|B}}{\det QQ^T}\qquad\Rightarrow\qquad g\eta=\frac{1}{\det QQ^T} .
\end{equation}
At real tangency the plane is orthogonal to its unique null direction $q(z_K)$. For finite $w_0$, $P_1$ is independent of $P_{123}(w_0)$ and hence spacelike, so $g,\eta>0$. In eq.~\eqref{eq:pinchint} the factor $1/\sqrt{g\eta}$ cancels the Jacobian in eq.~\eqref{eq:n6}. For a general amplitude, factorization gives $\mathcal M\simeq R_I/(s_I+i0)$ with $R_I=\sum_{\rm hel}\mathcal M_L\mathcal M_R$, so
\begin{equation}\label{eq:ctan}
c^\pm_\varepsilon=\pi R_I\prod_i|\sigma_i(w_0)|^{\Delta_i-1}\times\begin{cases}-i,&\text{crossing circles},\\-1,&\text{disjoint circles}.\end{cases}
\end{equation}

\paragraph{General Landau networks.} We use the Feynman parameters of eq.~\eqref{eq:feyn} for the $V-1$ on-shell propagators, with $\sum_K\alpha_K=1$. The stationary point of $\Psi=\sum_K\alpha_Ks_K$ has $\alpha_K\propto\beta_K$, the Landau multipliers of eq.~\eqref{eq:landau}, and near it
\begin{equation}
\Psi\simeq\Psi_*+\tfrac12\,x^T\mathcal Hx ,
\end{equation}
where $x$ are the $3V-5$ variables of section~\ref{sec:exp}. The position gradient of $\Psi_*$ has components $\xi_i=\sigma_iY_v\cdot\partial_{z_i}q_i$ as in eq.~\eqref{eq:limits}. It is non-zero, so $\Psi_*$ equals $D$ times a non-vanishing analytic factor. At a regular pinch with four distinct marks on each circle $\mathcal H$ is non-degenerate, and for $\beta_K>0$ it has $2V-3$ negative eigenvalues (appendix~\ref{app:coef}). The leading Schwinger integral over $x$ is an oscillatory Gaussian, giving
\begin{equation}\label{eq:cgen}
\tilde\cA_\varepsilon\supset-i\,(-1)^V\,\frac{(2\pi)^{(3V-5)/2}}{\sqrt{|\det\mathcal H|}}\,\rho_*R_*\,\Gamma\Big(\frac{3-V}{2}\Big)(\Psi_*+i0)^{\frac{V-3}{2}} .
\end{equation}
Here $R_*$ is the product of on-shell vertex amplitudes and $\rho_*$ the Mellin measure at the pinch, with the Jacobian of $\delta^4(Q\sigma)$. For odd $V\ge3$ we keep the non-analytic part,
\begin{equation}\label{eq:logV}
\Gamma\Big(\frac{3-V}{2}\Big)(\Psi_*+i0)^{\frac{V-3}{2}}\;\to\;\frac{(-1)^{(V-1)/2}}{\big(\frac{V-3}2\big)!}\,\Psi_*^{\frac{V-3}{2}}\log(\Psi_*+i0) .
\end{equation}
For $V=2$, $\mathcal H=-2g$ and $\Psi_*=\eta D_{A|B}$ reproduce eq.~\eqref{eq:ctan}.

\paragraph{Soft particles.} Emission from an on-shell line $K$ of finite energy puts several propagators on shell together in the soft limit. At unit powers partial fractions organize their sum by assignments $a$ of the soft particles to the $V$ circles (appendix~\ref{app:coef}). Each assignment carries the soft factor
\begin{equation}
\mathcal S_a=\prod_v\mathcal S_v .
\end{equation}
Here $\mathcal S_v$ is the multi-soft factor of the on-shell amplitude at circle $v$ for the particles assigned to it, and the lines $K$ at $v$ are among its hard particles. If the leading soft product vanishes identically as a function of the hard on-shell kinematics, we use the first non-zero homogeneous term of the full residue for that assignment and its degree $d_S$. This test precedes evaluation at the saddle. For monomial factors at fixed total degree the terms have the same power $e$ of eq.~\eqref{eq:main} and combine as in eq.~\eqref{eq:csoft}. The combined expression inherits the prescription of the original propagators.

\begin{figure}[t]
\centering
\includegraphics[width=0.95\textwidth]{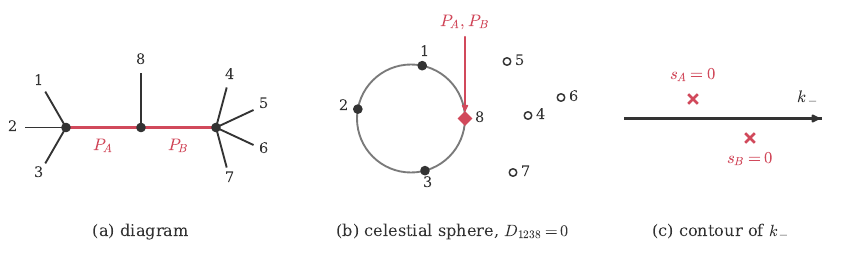}
\caption{The second exception for $n=8$, with $j=8$. (a) The two internal lines $A$ and $B$ meet particle $8$ at a cubic vertex. (b) At $D_{1238}=0$ the momenta $P_A$ and $P_B$ both point to $z_8$ (diamond). Particles $4,\dots,7$ (open dots) are off the circle but have finite energies. (c) The poles of the two propagators lie on opposite sides of the contour of the light-cone component $k_-$ of $P_A$, and they pinch it at $D_{1238}=0$ (appendix~\ref{app:coef}).}
\label{fig:collinear}
\end{figure}

\paragraph{Collinear internal lines.} For $n\ge8$ a cubic vertex can give an additional term at a wall. Let the vertex join particle $j$ to two internal lines $A$ and $B$, where $A$ carries the total momentum of exactly three particles $a,b,c$ and $B$ that of the other $n-4\ge4$ particles. The configuration
\begin{equation}\label{eq:collconf}
P_A=-x\,p_j,\qquad P_B=-(1-x)\,p_j,\qquad 0<x<1,
\end{equation}
puts both lines on shell with finite energies (figure~\ref{fig:collinear}). It exists only if $a,b,c,j$ lie on one circle. In appendix~\ref{app:coef} we integrate over the neighbourhood of this configuration. For $D_{abcj}\ne0$ the interior contribution with smooth side amplitudes is proportional to
\begin{equation}\label{eq:collpowers}
\frac1{|D_{abcj}|}\ \text{(scalars)},\qquad \sgn D_{abcj}\ \text{(gluons)},\qquad |D_{abcj}|\ \text{(gravitons)} .
\end{equation}
The coefficient involves the on-shell amplitudes on the two sides and the first non-zero term of the cubic vertex in transverse momentum. This term is linear for gluons and quadratic for gravitons. The contribution vanishes for MHV amplitudes. In eq.~\eqref{eq:collconf} the signs alternate around the circle, and $B$ together with $j$ forms an open channel. This requires at least three incoming and three outgoing particles.

For $|A|\ge4$ the scalar integral can diverge in the interior (section~\ref{sec:setup}). The gluon and graviton transverse integrals converge locally for smooth side amplitudes. If $j$ is active on a network of $A\cup\{j\}$, assume that varying its direction changes $D$ to first order. For non-integer exponent $e_A$, continuing from local integrability, the region away from $x=0,1$ can give $|D|^{e_A+1}$ for gluons and $|D|^{e_A+2}$ for gravitons, up to a sign (appendix~\ref{app:coef}). Such terms first occur at $n=9$.

\paragraph{Sums of seeds.} Denote by $c^\pm_\varepsilon$ the coefficient of a fixed $|D|^e(\log|D|)^k$ on either side. Including the Taylor expansion of each $R_\zeta$, eq.~\eqref{eq:seedsum} gives
\begin{equation}
c^\pm_\varepsilon\big[\tilde\cA_\varepsilon\big]=\sum_\zeta c^\pm_\varepsilon\big[R_\zeta\,\mathcal I_\varepsilon(\Delta+\zeta)\big] .
\end{equation}
Cancellation at one order can leave subleading singular terms.

\paragraph{Numerical checks.} At six points we fitted wall and tangency coefficients for scalars, gluons and gravitons at the predicted powers. For the eight-point chain we tested the relative logarithmic coefficient and phase at $\Delta_i=5$, off the physical weight plane, omitting the common Jacobian on both sides. We also tested the eight-point collinear term for scalars and gluons, using the same finite smearing of spectator poles in the gluon integral and prediction. The ancillary code uses Berends--Giele recursion \cite{Berends:1987me} and the Kawai--Lewellen--Tye relations \cite{Kawai:1985xq}.

\subsubsection{Presence rule}\label{sec:presence}
We first consider regular pinches as defined in section~\ref{sec:intro}.

\emph{A regular solution contributes in channel $\varepsilon$ only if the pinch point is real and lies in the closure of the integration region in the joint space of positions and energy rays, with positive Feynman parameters for the active lines} \cite{Hannesdottir:2022bmo,Hannesdottir:2022xki}.

At a regular wall pinch
\begin{equation}
\sum_{h\in H}\varepsilon_h\omega_h\,q_h=0,\qquad X_H\cdot q_h=0,\qquad\omega_h>0 .
\end{equation}
This is massless $2\to2$ scattering in the three-dimensional Minkowski space orthogonal to $X_H$. In the centre-of-mass frame the incoming and outgoing directions are $\pm\hat n$ and $\pm\hat n'$. They alternate on a great circle. A Lorentz transformation maps it to the circle through $H$ and preserves the cyclic order.

The same argument applies at each circle of a regular network, counting the internal particles at the touching points. Hence \emph{the signs alternate around each circle}. The Coleman--Norton condition $\beta_K>0$ requires forward propagation in $\dS$. For one active line we can always choose $\beta_K>0$. With several lines this condition excludes some networks.

Since each internal line is incoming at one end and outgoing at the other, a regular pinch with $V$ circles needs at least $V+1$ incoming and $V+1$ outgoing particles. With two incoming particles this leaves only walls containing both of them. The signs also alternate in the collinear configuration \eqref{eq:collconf}. For general degenerate limits, eqs.~\eqref{eq:limits} and \eqref{eq:ratios} constrain the locus but do not by themselves fix the channel.

For a regular pinch in the interior of its face, with the rescaled integral regular at $a_K=1$, use eq.~\eqref{eq:cwall}, \eqref{eq:ctan}, or \eqref{eq:cgen} with \eqref{eq:csoft}. For a single monomial with non-zero coefficient and generic weights, the kinematic factors are non-zero on at least one side. Sum all assignments and intermediate states at the same power and logarithmic order before testing for a singularity.

\subsubsection{Theory dependence}\label{sec:theory}
The candidate networks and the sign rule for regular pinches follow from momentum conservation and the propagators. The theory fixes the soft degree $d_S$ and the on-shell amplitudes entering the coefficients. When the leading soft product is non-zero, eqs.~\eqref{eq:cwallgen} and~\eqref{eq:ctan} give
\begin{equation}
\text{wall: }c^\pm_\varepsilon\propto\mathcal M_H\,\mathcal S,\qquad
\text{tangency: }c^\pm_\varepsilon\propto R_I=\sum_{\rm hel}\mathcal M_L\mathcal M_R .
\end{equation}
We now compare massless scalars with contact interactions or in $\phi^3$ theory, gluons in Yang--Mills theory, and gravitons in Einstein gravity. For gluons, $\mathcal M$ is a colour-ordered amplitude. We drop couplings and constant factors.

\paragraph{Soft factors at a wall.} Let one particle $s$ be off the circle, with energies $\sigma_h\propto u_h$ on the circle. The leading soft factors are (see ref.~\cite{Weinberg:1965nx} for gravitons)
\begin{equation}\label{eq:softlist}
\begin{split}
\text{constant contact}:\quad&\mathcal S=1,\\
\phi^3:\quad&\mathcal S=\sum_{h\in H}\frac{1}{s_{hs}}=\frac{1}{\sigma_s}\sum_{h\in H}\frac{1}{4\sigma_h|z_{hs}|^2},\\
\text{gluon}:\quad&\mathcal S=\frac{\langle ab\rangle}{\langle as\rangle\langle sb\rangle}\propto\frac{1}{\sigma_s}\,\frac{z_{ab}}{z_{as}z_{sb}},\\
\text{graviton}:\quad&\mathcal S=\sum_{h\in H}\frac{[sh]\langle hx\rangle\langle hy\rangle}{\langle sh\rangle\langle sx\rangle\langle sy\rangle}\propto\frac{1}{\sigma_s}\sum_{h\in H}\sigma_h\,\frac{\zb_{sh}\,z_{hx}z_{hy}}{z_{sh}\,z_{sx}z_{sy}} .
\end{split}
\end{equation}
The gluon and the graviton have positive helicity, $a$ and $b$ are the colour neighbours of $s$, and $x,y$ are reference points on which the sum does not depend. The last three have $d_s=-1$. When the leading term survives, the wall has the same exponent $e=\Delta_s-2$ in $\phi^3$ theory, gauge theory and gravity, and only the coefficients differ. The gluon coefficient depends on the positions of the two colour neighbours, and the graviton coefficient on all four particles of the circle.

\paragraph{Several soft particles.} For gluons and gravitons with a non-vanishing leading soft limit the multi-soft factor has degree $d_S=-|S|$. In $\phi^3$ theory $r$ soft particles can first combine into one line, which then attaches to a particle $h$ on the circle. The $r-1$ propagators inside this cluster have degree $-2$, and the propagator next to $h$ has degree $-1$: under $\sigma_S\to\lambda\sigma_S$
\begin{equation}
s_C=-\Big(\sum_{s\in C}\sigma_sq_s\Big)^2\to\lambda^2s_C,\qquad s_{h\cup S}\simeq-2\sigma_h\,q_h\cdot\sum_{s\in S}\sigma_sq_s\to\lambda\,s_{h\cup S},
\end{equation}
with $C\subseteq S$. Several clusters give a higher degree than one cluster, so $d_S=-2(|S|-1)-1$. For $\mathcal M_H\neq0$ and a surviving leading term the wall exponents are
\begin{center}
\begin{tabular}{@{}lcc@{}}
\toprule
theory & $d_S$ & $e$ at a wall\\
\midrule
constant contact & $0$ & $\sum_S\Delta_s-1$\\
$\phi^3$ & $1-2|S|$ & $\sum_S\Delta_s-2|S|$\\
gluons, gravitons & $-|S|$ & $\sum_S\Delta_s-|S|-1$\\
\bottomrule
\end{tabular}
\end{center}
So from two off-circle particles on, the exponent also distinguishes $\phi^3$ theory from gauge theory and gravity.

\paragraph{Helicities on the circle.} The four-point amplitude $\mathcal M_H$ of gluons or gravitons is non-zero only for two negative and two positive helicities. As an example, take the MHV gluon amplitude with negative helicities $j,l$. Only one seed contributes in eq.~\eqref{eq:seedsum},
\begin{equation}\label{eq:mhv}
\begin{split}
\mathcal M=\frac{\langle jl\rangle^4}{\langle12\rangle\langle23\rangle\cdots\langle n1\rangle}\quad&\Rightarrow\quad
\tilde\cA_\varepsilon\propto\frac{z_{jl}^4}{z_{12}z_{23}\cdots z_{n1}}\;\mathcal I_\varepsilon^{\rm contact}(\Delta+\zeta),\\
\zeta_j=\zeta_l=1,&\qquad \zeta_i=-1\quad(i\ne j,l),
\end{split}
\end{equation}
so each contributing wall has exponent
\begin{equation}
e=\sum_{s\in S}(\Delta_s+\zeta_s)-1 .
\end{equation}
If $j$ and $l$ lie on the circle, then $\mathcal M_H\neq0$ and $d_S=-|S|$, as in the table. If $j$ lies off the circle, then $\mathcal M_H=0$. The first non-zero term of the soft expansion has degree $+1$ in $\sigma_j$, and at $n=5$ the exponent changes from $\Delta_s-2$ to $\Delta_j$.

\paragraph{Larger Landau networks.} At a regular pinch the residue on the $V-1$ active lines is a sum of products of $V$ on-shell amplitudes. In $\phi^3$ theory the four-point factors are generically non-zero. For gluons and gravitons a non-zero tree with four or more particles requires at least two of each helicity. Each internal line adds one negative and one positive helicity. Counting external helicities $N_\pm$, including soft attachments, with all momenta outgoing gives
\begin{equation}
N_\pm+(V-1)\ge2V\qquad\Rightarrow\qquad V\le\min(N_+,N_-)-1 .
\end{equation}
Thus \emph{a regular pinch with non-zero gluon or graviton residue has at most $N_--1$ circles.} For MHV amplitudes ($N_-=2$) only walls remain, as in section~\ref{sec:gr}. Tangencies first become possible for NMHV amplitudes. At $n=6$ we tested eq.~\eqref{eq:ctan} at $e=-\tfrac12$ for NMHV gluons and gravitons. Chains require $N_-\ge4$.

\subsubsection{Integer weights and conformally soft currents}\label{sec:int}
At integer weights the coefficients can have poles. The form of the singular terms can change, but the bound on their location remains the same.

\paragraph{Location.} For the meromorphic family in section~\ref{sec:definition}, the bound \eqref{eq:KK} is uniform in the exponents after clearing poles. By theorem~18 of ref.~\cite{kashiwara1979holonomic} no singular direction has a component along the exponents. Thus regular values at integer weights and prescribed Laurent coefficients, including soft residues, have the same bound on their singular hypersurfaces.

\paragraph{Conformally soft currents.} Take a homogeneous amplitude regular at $a_K=1$. With the hard energies fixing the scale, suppose $\omega_s^{-d_s}\mathcal M\,\delta^4(Q\sigma)$ has a distributional Taylor expansion through order $k$. The term of order $k$ can give a pole at $b_s=\Delta_s+d_s=-k$, hence at $\Delta_s=1-k$ for gluons and gravitons with $d_s=-1$. Assume this pole is isolated in the joint family of independent weights and propagator powers before specialization. Its residue is the \emph{conformally soft current} \cite{Donnay:2018neh,Pate:2019mfs,Puhm:2019zbl,Adamo:2019ipt,Guevara:2021symmetry},
\begin{equation}\label{eq:current}
\mathcal J^{(k)}_s\equiv\mathop{\mathrm{Res}}_{b_s=-k}\tilde\cA_\varepsilon=\frac1{k!}\int\!\frac{\prod_{i\neq s}d\omega_i\,\omega_i^{\Delta_i-1}}{\mathrm{vol}\,\mathbb R_+}\;\partial_{\omega_s}^k\Big[\omega_s^{-d_s}\mathcal M\,\delta^4(Q\sigma)\Big]_{\omega_s=0} .
\end{equation}

\emph{Landau networks through $z_s$ are absent.} To see this, return to $\sum_i\omega_i=1$. By momentum conservation write each multiparticle invariant on the side omitting $s$. Take $\mathrm{Re}\,a_K$ sufficiently negative and the hard weights sufficiently large to differentiate to the required order even at overlapping zeros. Apart from explicit rational factors, $q_s$ now enters only through the momentum delta function, whose derivatives in $\omega_s$ are polynomial in $q_s$ at zero. After clearing angular denominators this bounded polynomial degree is preserved by meromorphic continuation of the isolated residue. Thus the current depends rationally on $z_s,\zb_s$ with poles only at coincidence (cf.~\cite{Ball:2022bgg} for generic hard kinematics).

\emph{Networks of the other $n-1$ particles can survive.} Suppose $\mathcal S_s\propto\sigma_s^{d_s}$ factors out of the multi-soft factor independently of the other soft energies. Away from resonances the term with all $k$ derivatives acting on the normal constraint in eq.~\eqref{eq:current} lowers the hard exponent $e'$ by $k$ if its coefficient survives,
\begin{equation}\label{eq:currentwall}
\mathcal J^{(k)}_s\propto|D|^{e'-k} .
\end{equation}
For $k=0$ the leading soft theorem inserts $\lim_{\omega_s\to0}\omega_s^{-d_s}\mathcal S_s$ inside the hard integral. On a fixed hard ray this simply multiplies the hard coefficient. At $n=5$ the one-sided wall term gives
\begin{equation}
\mathop{\mathrm{Res}}_{b_s=-k}\theta(\pm D)\,|D|^{b_s-1}\propto\delta^{(k)}(D) .
\end{equation}
For $k=0$ this reproduces the support of the four-point amplitude.

Where $e$ is an integer $p\ge0$, away from soft poles, the coefficients can have poles, which cancel between the two terms of eq.~\eqref{eq:main}. The finite remainder can contain $D^p\log|D|$ or a step $\sgn(D)\,D^p$.

\subsubsection{Loops}\label{sec:loops}
The Landau networks follow from momentum conservation and on-shell conditions alone, so they remain candidates at loop level. For loop amplitudes see refs.~\cite{Albayrak:2020saa,Gonzalez:2021dxw}. At one loop the singular terms can acquire logarithms. At an isolated six-point tangency, a term $\log^k(s_I)/s_I$ in the integrand gives powers up to $\log^k|D|$ times $|D|^{-1/2}$. At a single-soft wall, a relative factor $\omega_s^k\log^j\omega_s$ gives $|D_H|^{e+k}\log^j|D_H|$, since $\omega_s\propto|D_H|$. Logarithmic soft terms \cite{Sahoo:2018lxl} can contribute in this way. Loop amplitudes can also have further singularities, which we do not classify.

\section{The singularities determine the amplitude}\label{sec:uniq}
For gluon and graviton tree amplitudes, poles and residues suffice for reconstruction \cite{Benincasa:2007xk,Britto:2005fq}. We relate the cut at a tangency to lower-point amplitudes, then show how collinear and tangency expansions fix the residues under the assumptions of section~\ref{sec:recon}.

\subsection{Tangencies from unitarity}\label{sec:glue}
Near a tree pole $\mathcal M\simeq R_I/(s_I+i0)$. We absorb the propagator phase in the lower amplitudes so that $R_I=\sum_h\mathcal M_L\mathcal M_R$, where $h$ is the internal helicity. Then
\begin{equation}\label{eq:pv}
\frac{1}{s_I+i0}=\mathrm{PV}\frac1{s_I}-i\pi\,\delta(s_I).
\end{equation}

\paragraph{The cut.} In $\tilde\cA^-_\varepsilon$ we reverse the prescription in eq.~\eqref{eq:A} on all lines separating $A$ from $B$ ($A\subseteq I$, $B\subseteq\bar I$). Reversing one line at a time from $B$ to $A$ gives
\begin{equation}
\mathrm{Cut}\,\tilde\cA_\varepsilon=\tfrac12\big(\tilde\cA_\varepsilon-\tilde\cA^-_\varepsilon\big)=\sum_I\mathrm{Cut}_I\,\tilde\cA_\varepsilon ,
\end{equation}
where we keep the remaining separating lines at $+i0$ in $\mathcal M_L$ and $-i0$ in $\mathcal M_R$. All other prescriptions are unchanged. For regulated products we take this difference before continuation. Line $I$ contributes $-i\sin(\pi a_I)\theta(-s_I)|s_I|^{-a_I}$ for $0<\mathrm{Re}\,a_I<1$, tending in isolation to $-i\pi\delta(s_I)$. At $n=6$ only $I=A$ contributes.

\paragraph{Integral over the internal particle.} The delta function sets $P_I=\pm\omega q(z)$. With $p=\omega q(z)$ one has $d^3p/p^0=4\,\omega\,d\omega\,d^2z$, so
\begin{equation}
\int d^4p\,\delta(p^2)\,\theta(p^0)=2\int_0^\infty\omega\,d\omega\int d^2z ,
\end{equation}
and momentum conservation factorizes,
\begin{equation}
\delta^4(P_L+p)\,\delta^4(P_R-p)=\delta^4(P_L+P_R)\,\delta^4(P_L+p).
\end{equation}
We invert in a common strip and continue jointly. For $\tilde f(\Delta)=\int_0^\infty d\omega\,\omega^{\Delta-1}f(\omega)$,
\begin{equation}\label{eq:parseval}
\int_0^\infty\omega\,d\omega\,f(\omega)\,g(\omega)=\int_{-\infty}^\infty\frac{d\nu}{2\pi}\,\tilde f(c+i\nu)\,\tilde g(2-c-i\nu).
\end{equation}
For homogeneous amplitudes take $c=4-d_L-\sum_{i\in I}\mathrm{Re}\,\Delta_i$. One scale delta function fixes $\nu$, the other is stripped as in eq.~\eqref{eq:A}. Locally, where the internal energy is non-zero and the cut factorizes with well-defined products, we obtain
\begin{equation}\label{eq:glue}
\boxed{\;
\mathrm{Cut}_I\,\tilde\cA_\varepsilon=-2\pi i\sum_{h,\pm}\int d^2z\;\tilde\cA_L\big(\dots;\mathcal O^\pm_{\Delta_I,h}(z)\big)\;\tilde\cA_R\big(\mathcal O^\mp_{2-\Delta_I,-h}(z);\dots\big)\;}
\end{equation}
with
\begin{equation}
\Delta_I=4-d_L-\sum_{i\in I}\Delta_i ,
\end{equation}
where $d_L$ is the degree of $\mathcal M_L$ and $d_L+d_R-2=d$. Without homogeneity the $\nu$ integral remains. The full pairing requires compatible factorization also at coincident directions and endpoints. Taking separate finite parts or imposing the on-shell delta function before continuing a singular product can change the cut.

\paragraph{Singular part.} Orient $D=D_{A|B}$ so that each contributing $s_I$ increases with $D$. For an isolated power without logarithms, assume the opposite boundary values
\begin{equation}
\tilde\cA_\varepsilon=f+(D+i0)^eG,\qquad\tilde\cA^-_\varepsilon=f^-+(D-i0)^eG^-
\end{equation}
with analytic backgrounds and coefficients, grouping powers that differ by integers. Write the corresponding cut as $|D|^e\kappa_\pm$ for $\pm D>0$. The two boundary values give, order by order,
\begin{equation}
2\kappa_+=G-G^-,\qquad2\kappa_-=e^{i\pi e}G-e^{-i\pi e}G^- .
\end{equation}
We eliminate $G^-$ and obtain, for $e\notin\mathbb Z$,
\begin{equation}\label{eq:cutsing}
G=\frac{\kappa_--e^{-i\pi e}\kappa_+}{i\sin\pi e} .
\end{equation}
At integer $e$ one must continue before taking the limit, where possible. At $n=6$ disjoint circles give no real roots, hence $\kappa_-=0$. Then $e=-\tfrac12$ gives $G=\kappa_+$, reproducing eq.~\eqref{eq:pinchint} on both sides.

\subsection{Two circles}
At $n=6$ both four-point amplitudes in eq.~\eqref{eq:glue} are supported on circles. With $\sigma_I=\pm1$ and the unit Jacobian of section~\ref{sec:coef},
\begin{equation}
\tilde\cA_L\propto\delta\big(X_A\cdot q(z)\big),\qquad\tilde\cA_R\propto\delta\big(X_B\cdot q(z)\big).
\end{equation}
For transverse crossings the delta functions localize $z=x+iy$ at the two intersections. There $X_A$ and $X_B$ are orthogonal to $q(z)$. Since $\partial_xq\cdot\partial_xq=\partial_yq\cdot\partial_yq=4$ and $\partial_xq\cdot\partial_yq=0$, the Jacobian is
\begin{equation}
\Big|\frac{\partial(X_A\cdot q,\,X_B\cdot q)}{\partial(x,y)}\Big|=4\sqrt{X_A^2X_B^2-(X_A\cdot X_B)^2}=4\sqrt{D_{A|B}} .
\end{equation}
Summing over intersections $z_\pm$ with the prescribed energy signs at $|\sigma_I|=1$ gives
\begin{equation}\label{eq:gluesix}
\mathrm{Cut}_I\,\tilde\cA_\varepsilon=-\frac{i\pi}{2\sqrt{D_{A|B}}}\sum_{z=z_\pm}^{\rm allowed}R_I\prod_{i=1}^6|\sigma_i|^{\Delta_i-1} .
\end{equation}
We take the limit from the crossing side. At a physical tangency with all energies non-zero both allowed roots tend to $z_K$. Their equal limits give $-i\pi R_I\prod_i|\sigma_i|^{\Delta_i-1}$ in eq.~\eqref{eq:ctan}.

For $n>6$ the ordinary soft region $\omega_s\sim|D_{A|B}|$ shifts the roots. The cut can contribute on both sides. Equation~\eqref{eq:cutsing} assumes the boundary values $(D\pm i0)^e$ with $e\notin\mathbb Z$.

\subsection{Reconstruction of gluon and graviton tree amplitudes}\label{sec:recon}
Consider two rational gluon or graviton tree amplitudes $\mathcal M,\mathcal M'$ at $n\ge6$ with the same helicities, the usual little-group weights and the coupling-stripped dimensions \eqref{eq:treedim}. Allow poles only at $\langle ij\rangle=0$, $[ij]=0$ and $s_I=0$, with simple multiparticle poles. We assume a common Mellin prescription compatible with the weight shifts and simultaneous pole cancellations below. \emph{If all collinear terms \eqref{eq:chiralpowers} and all singular terms at tangencies agree to every order, for all pairs, weights and channels, then $\mathcal M=\mathcal M'$.}

Uniqueness does not require factorization. We use it to supply residues from lower points. At five points eq.~\eqref{eq:n5} already gives the amplitude times known factors.

For $\delta\mathcal M=\mathcal M-\mathcal M'$ we combine shifts at $\sum_i\omega_i=1$, using one regulator line for all finite parts. In both tests $\omega_r$ stays bounded below. We clear all poles simultaneously except, in the second test, one denominator bounded away from zero at each fixed point on the disjoint side. For large $\mathrm{Re}\,\Delta_i$ with $i\ne r$ the cleared integral is regular at $a_J=1$. Indeed, each factor $(s_J+i0)^{1-a_J}$ involves a non-zero quadratic on $\ker Q$, since the spans on the two sides intersect in at least a plane and no real plane is totally null. On a bounded radial annulus factor these quadratics along a generic direction. H\"older's inequality gives local integrability for sufficiently small exponents of all linear factors. We change scale only after evaluating the cleared sum.

\paragraph{Two-particle poles.} Take $i,j$ outgoing and two legs incoming, one labelled $r$. After merging $i,j$ choose directions admitting positive energies, with no four distinct directions concyclic. For the leading celestial collinear limits see refs.~\cite{Fan:2019emx,Pate:2019lpp}. On both branches we keep all terms of the form
\begin{equation}\label{eq:chiralpowers}
z_{ij}^{\,k}\,\zb_{ij}^{\,l},\qquad k,l\in\mathbb Z,\qquad k<0\ \text{or}\ l<0 .
\end{equation}
These include radially suppressed terms like $\zb_{ij}^3/z_{ij}$. Off coincidence multiply $\delta\mathcal M$ by enough factors $s_J/\omega_r^2$ to clear all poles simultaneously, including $(s_{ij}/\omega_r^2)^m$ for the chosen pair. Each factor acts by finite weight shifts as in eq.~\eqref{eq:WI}. Apart from powers of $\omega_r$ the result is polynomial in spinors by the argument below, hence in energies at $\omega_r=1$ by integer helicity.

Neither incoming energy can vanish at fixed total energy, so the region at $\omega_r=1$ has compact closure. At coincidence each feasible face retains at least five distinct directions since $i,j$ have equal signs. Four besides $r$ give independent columns of $Q$. Thus the constraints are transverse to every such face. Triangulating with the analytically varying vertices gives an analytic integral at convergent weights, then by continuation.

By hypothesis \eqref{eq:chiralpowers} cancel at every shifted weight, so multiplication by $(z_{ij}\zb_{ij})^m$ leaves no Taylor terms with either index below $m$. After summing the shifts meromorphically, take $\Delta_a=1+k_a$ for $a\ne r$, $k_a$ non-negative integers, compensating with $\Delta_r$. All polynomial moments of these Taylor coefficients vanish, hence so do the coefficients as compactly supported energy distributions, by analyticity of their Fourier transforms. Solving four constraints in the interior and testing in the remaining energies gives divisibility of the cleared numerator by $z_{ij}^m\zb_{ij}^m$ since the Jacobian is non-zero. Complexifying makes $z_{ij},\zb_{ij}$ independent. Undoing the other factors at generic points excludes both chiral poles.

\paragraph{Multiparticle poles.} Suppose that $\delta\mathcal M$ has a pole at $s_I=0$. We first remove all other poles. Choose a leg $r$ in a hard triple $A\subseteq I$ and set
\begin{equation}\label{eq:WI}
W_I=\prod_{J\neq I}\frac{s_J}{\omega_r^2},\qquad \frac{s_J}{\omega_r^2}=4\sum_{\substack{i<j\\ i,j\in J}}\varepsilon_i\varepsilon_j\,\frac{\omega_i\omega_j}{\omega_r^2}\,|z_{ij}|^2 ,
\end{equation}
where $J$ runs over the other multiparticle partitions once each. Each $\omega_i/\omega_r$ shifts two weights oppositely, so the transform of $W_I\,\delta\mathcal M$ has vanishing singular part. At $\omega_r=1$ we now have
\begin{equation}
W_I\,\delta\mathcal M=\frac{N}{s_I},
\end{equation}
with $N$ polynomial in energies. At an isolated tangency with $B\subseteq\bar I$, appendix~\ref{app:coef} tests the even and odd parts by varying soft weights and inserting a shifted hard energy. The disjoint-side expansion forces $N$ to vanish on both nearby real roots on the crossing side. Varying tangential positions as well as positive soft energies gives an open real patch of $s_I=0$, which we complexify. Where the $\lambda_i$ span two dimensions on each side, the conserving $\tilde\lambda_i$ map onto arbitrary $P_I$. Thus $\det P_I=0$ is irreducible, the excluded ranks having codimension at least two. For any distinct partition $J$ one can support generic conserved momenta on four legs split $2+2$ by $J$ but not by $I$. Thus $s_J$ is generically non-zero there and $\delta\mathcal M$ has no pole at $s_I=0$.

\paragraph{No polynomial.} $\delta\mathcal M$ is now a function without poles on the variety
\begin{equation}
\sum_{i=1}^n\lambda_i\tilde\lambda_i=0 .
\end{equation}
Over rank-two $\lambda$ the solutions form a vector bundle of total dimension $4n-4$. Lower ranks give dimension at most $3n-1$, hence no further component. This complete intersection is singular only where both spinor matrices have rank at most one, of codimension $2n-5$. Thus it is normal and $\delta\mathcal M$ is polynomial. Leg $i$ requires at least $2|h_i|$ spinors of dimension $\tfrac12$, so
\begin{equation}\label{eq:treedim}
\dim\delta\mathcal M\ge\sum_i|h_i|=\begin{cases}n&\text{(gluons)},\\2n&\text{(gravitons)},\end{cases}\qquad
\dim\mathcal M_n=\begin{cases}4-n&\text{(Yang--Mills)},\\2&\text{(gravity)}.\end{cases}
\end{equation}
Thus $\delta\mathcal M=0$. The total weight fixes the dimension via $\sum_i\Delta_i+\dim\mathcal M_n=4$.

\paragraph{Remarks.} With factorization, collinear limits can supply lower-point amplitudes given enough independent helicity projections. A closed recursion from leading OPE coefficients remains open.

We used no walls as input. Translations constrain support, cuts probe factorization and collinear terms probe the OPE.

For scalars or higher derivatives, allowed polynomials modulo on-shell identities give contact terms contributing only walls at separated points.

Existence requires compatible residues. Four-point consistency gives the Jacobi identity for gluons \cite{Benincasa:2007xk} and universal graviton coupling within each interacting massless sector \cite{McGady:2013sga}. Arkani-Hamed, Rodina and Trnka fixed gluon and graviton tree amplitudes by gauge invariance, cubic poles and power counting \cite{Arkani-Hamed:2016rak}. N\"utzi and Reiterer used recursive factorization \cite{Nutzi:2018vkl}. Hu and Pasterski studied celestial BCFW recursion \cite{Hu:2022bpa}.

\paragraph{Expansion around a wall.}\label{sec:wallexp} Take two incoming legs, both on the wall, and all $\gamma_s$ of one sign. At $|\sigma_m|=1$, eq.~\eqref{eq:wallid} gives a fixed simplex $\sum_s t_s=1$ with $t_s=|\gamma_s|\omega_s/|D_H|$ on the supported side. Choose the side of each propagator with at most two hard legs. With two, the invariant has a non-zero limit. With one or none, its leading terms are linear or quadratic in soft energies, respectively, with a common sign. After extracting soft powers, inverse monomials in $t_s$ thus bound the propagators uniformly, allowing termwise integration for large $\mathrm{Re}\,\Delta_s$,
\begin{equation}
\tilde\cA_\varepsilon=|D_H|^e\sum_{k\ge0}a_kD_H^k ,
\end{equation}
where $a_k$ integrates the coefficient of $D_H^k$ in the full rescaled density, including the solved hard energies, Mellin factors and Jacobian. For known propagators and a finite-dimensional numerator ansatz, the full momentum-space expansion on an open patch for all soft ratios fixes the numerator modulo on-shell identities by analyticity. The kernels of the successive truncations therefore decrease to zero in finitely many steps. This argument uses the coefficients before integration over the ratios.

\section{Towards a definition of celestial CFT}\label{sec:def}
In a unitary Euclidean CFT a normally convergent OPE implies analyticity at separated points. As shown in section~\ref{sec:trans}, a connected massless celestial amplitude with $n\ge4$ in a fixed channel can have this property only if it vanishes at all separated points. We examine mixtures of incoming and outgoing operators, the OPE and other bases, then propose conditions for celestial correlators.

\subsection{Combinations of incoming and outgoing operators}\label{sec:mix}
The support argument applies to each fixed channel. In the sum \eqref{eq:introcomb} several channels can contribute at the same positions. To see when translations allow us to separate them, let the coefficients depend on the weight,
\begin{equation}
\mathcal O_\Delta=\xi^+(\Delta)\,\mathcal O^+_\Delta+\xi^-(\Delta)\,\mathcal O^-_\Delta .
\end{equation}
A translation multiplies the momentum-space operator by $p^\mu=\pm\omega q^\mu$, and $\omega$ raises the weight by one \cite{Stieberger:2018onx,Law:2019glh},
\begin{equation}
[P^\mu,\mathcal O^\pm_\Delta(z)]=\pm q^\mu(z)\,\mathcal O^\pm_{\Delta+1}(z).
\end{equation}
So
\begin{equation}
[P^\mu,\mathcal O_\Delta]=q^\mu\,\mathcal O'_{\Delta+1},\qquad\mathcal O'_{\Delta+1}=\xi^+(\Delta)\,\mathcal O^+_{\Delta+1}-\xi^-(\Delta)\,\mathcal O^-_{\Delta+1}.
\end{equation}

\paragraph{Assumption.} We act on the full Mellin family before stripping the scale integral or taking Laurent coefficients. Wherever the shifts are defined, we assume that $\mathcal O_{\Delta+1}$ and $\mathcal O'_{\Delta+1}$ belong to the theory and that their correlators, with either choice independently on each mixed leg, are real-analytic at non-coincident points.

At the common final weight $\Delta+1$ the two combinations of $\mathcal O^\pm_{\Delta+1}$ have determinant
\begin{equation}
-\xi^+(\Delta+1)\,\xi^-(\Delta)-\xi^-(\Delta+1)\,\xi^+(\Delta).
\end{equation}
Where the coefficients are regular and this determinant is non-zero on every mixed leg, we recover each fixed channel at the final weights. For $n\ge4$, the argument of section~\ref{sec:trans} then forces each of these amplitudes to vanish at non-coincident points. Where the ratios exist, degeneracy requires
\begin{equation}\label{eq:exc}
r(\Delta+1)=-r(\Delta),\qquad r=\xi^-/\xi^+ .
\end{equation}
This excludes constant non-zero $\xi^\pm$. If just one coefficient vanishes, the sign is fixed. An example of eq.~\eqref{eq:exc} is $r=e^{\pm i\pi(\Delta-1)}$. Up to normalization the two integrals combine into one over the real line with weight $(\sigma\pm i0)^{\Delta-1}$ and a common prescription at zero.

\paragraph{The exceptional case at $n=5$.} By eq.~\eqref{eq:cramer} only $\varepsilon=\pm\sgn k$ are open at generic positions. Suppose that reversing all momenta at fixed labels relates the amplitudes by a constant phase. Without translation closure we then have
\begin{equation}
\langle\mathcal O_1\cdots\mathcal O_5\rangle=C(\Delta)\,F(k)\prod_{i=1}^5|k_i|^{\Delta_i-1},
\end{equation}
where $C$ depends on positions only through the signs of $k_i$. The scale integral $F$ of $\mathcal M$ depends on the weights only through $\sum_i\Delta_i$ in a common prescription. For homogeneous amplitudes we strip the scale delta first. Shift $\Delta_s$ by $\delta\notin\mathbb Z$ and $\Delta_j$ by $-\delta$. The ratio of the shifted correlator to the original one, where defined, is
\begin{equation}
\frac{C(\Delta')}{C(\Delta)}\,\Big|\frac{k_s}{k_j}\Big|^{\delta}.
\end{equation}
Along a generic path transverse to $k_s=0$ with $k_j\ne0$, a quotient of two non-zero real-analytic functions has integer order. Here the order would be $\delta$. Thus an analytic family continuous in the weights on an open set at fixed sum must vanish, since a non-zero value persists under small shifts.

\paragraph{Tree amplitudes.} The wall coefficients give a test for cancellation at fixed weights, with arbitrary position-independent channel coefficients.

Let $n\ge5$ and identify reversed channels up to a fixed phase. Assume that each open channel admits a regular wall $H$ with alternating hard signs and $\mathcal M_H\ne0$. For these signs assume eq.~\eqref{eq:cwall} applies with a single monomial in the signed soft energies, integer powers $d_s$ and a common angular coefficient generically non-zero for every choice of sides of the circle. Assume no other pinch in the channel sum contributes at this power. For each such $S$ require
\begin{equation}\label{eq:nonint}
\Delta_s\notin\mathbb Z\quad(s\in S),\qquad\sum_{s\in S}\Delta_s\notin\mathbb Z .
\end{equation}
\emph{Under these assumptions at generic weights, $\sum_\varepsilon\xi_\varepsilon\tilde\cA_\varepsilon$ with constant coefficients is real-analytic across all walls only if it vanishes identically.} On the principal series $\Delta_s=1+i\nu_s$, eq.~\eqref{eq:nonint} excludes $\nu_s=0$ and $\sum_S\nu_s=0$.

Fix the hard signs and combine the coefficients of each reversed pair into $\xi_\varepsilon$, including the phase. For all $d_s$ odd, eq.~\eqref{eq:cwall} gives the coefficient of $|D_H|^e$ up to common factors,
\begin{equation}
\xi_\varepsilon\,\sin(\pi b_{S_-})\prod_{s\in S}\varepsilon_s,\qquad b_{S_-}=\sum_{s\in S_-}b_s ,
\end{equation}
where $S_-=\{s:g_s\varepsilon_s<0\}$ and $g_s=\sgn(\varepsilon_m D_H\gamma_s)$. Each $z_s$ can lie on either side of the circle. Cancellation thus gives $2^{|S|}$ equations for the $2^{|S|}$ coefficients, one for each choice of the $g_s$. Multiplying each equation by $\prod_s g_s$ makes the matrix elements depend only on the products $g_s\varepsilon_s$. The eigenvectors are $\prod_{s\in T}\varepsilon_s$ for $T\subseteq S$. Up to a sign and a common non-zero factor the eigenvalues are
\begin{equation}\label{eq:eigen}
\prod_{s\in T}\cos\frac{\pi b_s}2\;\prod_{s\in S\setminus T}\sin\frac{\pi b_s}2\;\sin\frac{\pi(b_S-|S\setminus T|)}2,\qquad b_S=\sum_{s\in S}b_s .
\end{equation}
For a soft factor that is even in $\sigma_s$, $\cos$ and $\sin$ are exchanged for that $s$, and $|S\setminus T|$ is replaced by the number of sines. The numbers $b_s=\Delta_s+d_s$ and $b_S$ are not integers by eq.~\eqref{eq:nonint}, so no eigenvalue vanishes. Hence $\xi_\varepsilon=0$ for all channels with these signs on $H$. By assumption such walls cover every open channel. For a sum of distinct soft monomials the matrix argument need not apply.

Cotler, Dhivakar and Jensen studied a dictionary that combines the incoming and the outgoing oscillators into one Carrollian field in $\phi^3$ theory, and found that it does not remove the non-locality \cite{Cotler:2025npu}.

\subsection{Operator product expansion}\label{sec:ope}
For the Euclidean OPE \cite{Pappadopulo:2012jk}, assume normal convergence of
\begin{equation}\label{eq:ope}
\sum_{h,\bar h}c_{h\bar h}\,z_{12}^{h}\,\zb_{12}^{\bar h}
\end{equation}
locally in the independent complex variables $z_{12},\zb_{12}$, with branches fixed, throughout a punctured disc about $z_2$ excluding the other insertions. Such an expansion is real-analytic on the Euclidean slice. A celestial amplitude can be singular at the wall
\begin{equation}
D_{12kl}=8\,|z_{1k}z_{2l}|^2\,\mathrm{Im}\frac{z_{12}z_{kl}}{z_{1k}z_{2l}}=0 .
\end{equation}
As a condition on $z_1$, this is the circle through $z_2,z_k,z_l$, which enters every disc around $z_2$. Near $z_2$, the points $z_1$ and $z_2$ are adjacent on the circle, so a regular wall pinch requires $\varepsilon_1=-\varepsilon_2$. If a non-zero wall singularity persists arbitrarily close to $z_2$, it precludes this convergence throughout the punctured disc. This leaves open expansions in smaller regions or in distributions.

At fixed $|z_{12}|$, let $z_{12}=|z_{12}|e^{i\varphi}$ cross the wall transversely at $\varphi_0$. Localizing there, a generic non-integer power contributes at large spin $J=h-\bar h$, up to phases, as
\begin{equation}
\int d\varphi\;e^{-iJ\varphi}\,|\varphi-\varphi_0|^e\propto|J|^{-e-1}.
\end{equation}
For $\mathrm{Re}\,e\le-1$ a surviving tail fails to decay and requires a distributional interpretation. At four points the transverse delta has degree $-1$. Refs.~\cite{Atanasov:2021cje,Chang:2021wvv} expand amplitudes supported on $z=\zb$ in conformal blocks and partial waves. Liu and Ma studied five- and six-point scalar conformal block expansions \cite{Liu:2024lbs}. The tree-level MHV OPE of gluons and gravitons is known to all orders in the collinear expansion \cite{Adamo:2022wjo,Ren:2023trv}. For holomorphic multicollinear limits see ref.~\cite{Ball:2023sdz}.

Gluing at a regular tangency differs from the OPE. In the OPE one inserts a complete set of states on a circle around two points. In eq.~\eqref{eq:glue} a single particle is integrated over the whole sphere, joining an outgoing operator to an incoming one. At six points the two solutions merge when the circles touch. Liu and Ma expanded $\mathbb S^\dagger\mathbb S=1$ for four-point celestial amplitudes in conformal partial waves \cite{Liu:2024vmx}. Equation~\eqref{eq:glue} gives the cut of a single amplitude in position space.

\subsection{Shadow, light-ray and Carrollian operators}\label{sec:bases}
\paragraph{Shadow transform.} For both the shadow transform and the light transform below, we assume an isolated transverse intersection away from endpoints, a non-resonant exponent and a non-zero transformed coefficient. For a scalar particle $k$ on a wall, $D_H$ as a function of the position $w$ of particle $k$ vanishes on the circle through the other three points. The transformed amplitude contains
\begin{equation}
\int d^2w\,|z_k-w|^{2\Delta_k-4}\,|D_H(w)|^e .
\end{equation}
A singularity can arise when the singular point $w=z_k$ of the kernel reaches the circle. The region $|w-z_k|\sim|D_H(z_k)|$ gives
\begin{equation}
|D_H(z_k)|^{e'},\qquad e'=2+(2\Delta_k-4)+e=e+2\Delta_k-2 .
\end{equation}
At $n=4$ the delta function restricts the scalar integral to the circle \cite[eq.~(4.1)]{Fan:2023scalar}. Rescaling near the transformed point gives $|z-\zb|^{2\Delta_k-3}$. For the gluon analogues see refs.~\cite{Fan:2021isc,Fan:2021pbp}.

\paragraph{Light transform.} In split signature $z$ and $\zb$ are independent and real, and the light transform integrates over one of them with a kernel $|\zb_k-\bar w|^{\gamma}$. At a transverse intersection the same estimate gives $e'=e+\gamma+1$. For $n=4$ this agrees with the light-transformed gluon correlators of ref.~\cite{Hu:2022syq}.

\paragraph{Carrollian basis.} The Fourier kernel $e^{-i\varepsilon_s\omega_su_s}$ replaces $\omega_s^{\Delta_s-1}$, with $u_s$ the retarded time. At fixed scale it tends to one as the particles off the wall become soft. Thus $\Delta_s=1$ for soft power counting and $b_s=1+d_s=0$ for the leading $1/\omega_s$ soft factors of gluons and gravitons. For five gluons with $\sigma=\lambda k$, a derivative in $u_j$ on a hard leg removes the logarithmic divergence at $\lambda=0$. With damping at infinity, $k\cdot u\ne0$ and a non-zero leading soft factor,
\begin{equation}
\partial_{u_j}\int_0^\infty d\lambda\;\mathcal M(\lambda k)\,e^{-i\lambda k\cdot u}\;\propto\;\frac{\theta(\pm D^{(s)})}{D^{(s)}}
\end{equation}
on the allowed side away from $D^{(s)}=0$.

At fixed scale one time derivative per leg corresponds to $\Delta_i=2$. For MHV gluons at an isolated wall with $n\ge5$, eq.~\eqref{eq:mhv} gives $p=n-5+2N_-^S$, where $N_-^S$ counts negative helicities in $S$. This power agrees with ref.~\cite{Tireli:2026zjk} when strictly positive energy solutions persist at the wall. On the hard ray $k$ with $|k_m|=1$ and $k\cdot u\ne0$, strip off $(-i)^n\prod_i\varepsilon_i\int_0^\infty d\lambda\,\lambda^{n-1}e^{-i\lambda k\cdot u}$. The jump in the coefficient of $D_H^p$ follows by combining the fixed-scale coefficients \eqref{eq:cwall} as $c^+_\varepsilon-(-1)^p c^-_\varepsilon$ before taking $\Delta_i\to2$.

\paragraph{External particles off the mass shell.} In their mass regularization, Liu and Ma replace each massless state by a limiting combination of massive and tachyonic states \cite{Liu:2025voe}. A massive particle enters through
\begin{equation}
\int_{H_3}d^3\hat p\,(-\hat p\cdot q)^{-\Delta}\,\mathcal M(m\hat p,\dots),
\end{equation}
with a smooth kernel at finite $\hat p$. Since the integral runs over $\hat p$, the insertion no longer fixes a null momentum direction as required by the support argument of section~\ref{sec:trans}. Analyticity of the integral also requires control at infinity.

\subsection{Incoming and outgoing operators}\label{sec:halves}
Momentum conservation requires both incoming and outgoing particles. We now consider the two sets of asymptotic operators separately.

The one-particle space of massless particles splits by angular support. For a region $U\subset S^2$ and its complement $U'$ the Fock space factorizes,
\begin{equation}
\mathcal F=\mathcal F(U)\otimes\mathcal F(U') .
\end{equation}
The tensor product is graded for fermions. Let $\mathcal R(U)$ be the full algebra of bounded operators on $\mathcal F(U)$, including odd operators for fermions. Then
\begin{equation}
[\mathcal R(U),\mathcal R(\tilde U)]=0\qquad(U\cap \tilde U=\emptyset),
\end{equation}
with graded commutators for fermions. Lorentz transformations map $\mathcal R(U)$ to $\mathcal R(\Lambda U)$, and translations preserve each $\mathcal R(U)$. A theory with these properties and no coupling between different points is called \emph{ultralocal}. The incoming and outgoing theories are ultralocal, with the same free algebra for fixed particle content. Interactions enter through the unitary map $\mathbb S$ between them. We assume that $\mathbb S$ commutes with the Poincar\'e group and fixes the vacuum and every one-particle vector.

\paragraph{Non-locality of $\mathbb S$.} \emph{Under these Fock-space assumptions, if $\mathbb S$ maps the operators of one disc $U$ into the operators of a larger disc $\tilde U$ whose complement has interior,
\begin{equation}\label{eq:loc}
\mathbb S\,\mathcal R(U)\,\mathbb S^{-1}\subset\mathcal R(\tilde U),
\end{equation}
then $\mathbb S=1$.}

Assume that $\mathbb S$ fixes all $(n-1)$-particle states. By Lorentz covariance eq.~\eqref{eq:loc} holds for every M\"obius image of the pair. Send an interior point of $U$ to zero and a point outside the closure of $\tilde U$ to infinity. For distinct directions $z_1,\dots,z_n$ we can now shrink the bounded image of $\tilde U$ and rotate zero to $z_1$, so $z_1\in U$ and $z_2,\dots,z_n$ lie outside $\tilde U$. Take a one-particle packet $\psi_1$ in $U$ and an $(n-1)$-particle packet $\Phi$ in $\tilde U'$. Let $B=|\psi_1\rangle\langle\Omega_U|$ on $\mathcal F(U)$, with $\Omega_U$ its vacuum. Ordering $\mathcal F(\tilde U)$ first, $B'=\mathbb S B\mathbb S^{-1}\in\mathcal R(\tilde U)$ acts only on the first factor. Thus
\begin{equation}
\mathbb S(\psi_1\otimes\Phi)=B'\,\mathbb S(\Omega_{\tilde U}\otimes\Phi)=B'(\Omega_{\tilde U}\otimes\Phi)=\psi_1\otimes\Phi .
\end{equation}
The second equality uses induction and the last uses $B'\Omega=\mathbb S\psi_1=\psi_1$ for the full vacuum $\Omega$. Such packet products span a dense subspace since angular coincidences have measure zero. Hence $\mathbb S=1$ by induction.

Thus non-trivial scattering violates eq.~\eqref{eq:loc} for every such pair of discs. The argument is independent of perturbation theory. In gauge theory and gravity the infrared problem makes the Fock-space description formal.

\subsection{Conditions}\label{sec:cond}
We propose the following conditions, motivated by massless tree amplitudes.
\begin{center}\small
\renewcommand{\arraystretch}{1.25}
\begin{tabular}{@{}>{\raggedright}p{2.7cm}>{\raggedright}p{3.5cm}>{\raggedright\arraybackslash}p{7.9cm}@{}}
\toprule
 & unitary Euclidean CFT & celestial CFT\\
\midrule
Operators & $(\Delta,J)$ & $\mathcal O^\pm_{\Delta,h}(z)$ for each massless particle, $\Delta\in1+i\mathbb R$, continued in $\Delta$\\
Symmetry & $SL(2,\mathbb C)$ & $SL(2,\mathbb C)$ and translations, $[P^\mu,\mathcal O^\pm_\Delta]=\pm q^\mu\mathcal O^\pm_{\Delta+1}$\\
Weights & -- & meromorphic at tree level, with possible soft poles at $\sum_{s\in C}\Delta_s+d_C=0,-1,-2,\dots$ for soft sets $C$\\
Non-coincident points & real-analytic & generic real singular hypersurfaces on Landau networks, with alternating signs at regular pinches\\
Composition & convergent OPE & OPE poles at coincidence and gluing \eqref{eq:glue} at regular tangencies with well-defined cuts\\
Exchange & crossing symmetry & permutation symmetry and crossing $\omega\to-\omega$ in momentum space before the Mellin transform\\
Positivity & reflection positivity & unitarity of the map $\mathbb S$ between incoming and outgoing states\\
\bottomrule
\end{tabular}
\end{center}
The first two conditions are kinematic. For an invertible Mellin transform admitting the indicated shifts before removing the scale integral, the translation Ward identity gives, at regular points of the momentum constraint,
\begin{equation}
\sum_i\varepsilon_iq_i^\mu\,\tilde\cA_\varepsilon(\Delta_i+1)=0\;\;\Leftrightarrow\;\;\Big(\sum_ip_i^\mu\Big)\cA=0\;\;\Rightarrow\;\;\cA=\delta^4\Big(\sum_ip_i\Big)\mathcal M ,
\end{equation}
with the scale factor understood. Soft logarithms can give higher-order poles in the weights. Uniqueness for $n\ge6$ also uses rationality, the Mellin prescription, pole and power-counting assumptions of section~\ref{sec:recon} and the full singular data. At loop level further singularities can occur and gluing involves multiparticle states.

We do not know a general form of the last condition as a condition on correlators at given points.

\paragraph{Correlators with a source.} A source can absorb the total momentum of the external particles, so the circle separation criterion of section~\ref{sec:trans} no longer applies. Let $F$ be a tree form factor of a gauge-invariant local scalar operator creating $n$ outgoing particles, of energy degree $d_F$ and regular at zero source momentum. For $P=\sum_i\omega_iq_i$ define
\begin{equation}\label{eq:G}
G(z,\Delta)=\int\frac{\prod_id\omega_i\,\omega_i^{\Delta_i-1}}{\mathrm{vol}\,\mathbb R_+}\;F(\omega,z)\,(-P^2)^{-\Delta_F/2},\qquad\Delta_F=\sum_i\Delta_i+d_F .
\end{equation}
For outgoing particles $-P^2$ and the massless denominators are sums of $4\omega_i\omega_j|z_{ij}|^2$. In each energy ordering, dividing each sum by the product of its two largest energies leaves a positive analytic function of successive energy ratios. With a regular numerator as in eq.~\eqref{eq:tree}, $G$ is analytic at separated points away from weight poles. To define $G_\varepsilon$ we cross $F$ with its phases, set $P=\sum_i\varepsilon_i\omega_iq_i$ and fix the Feynman boundary values \emph{before} integrating over $\omega_i>0$ on $\sum_i\omega_i=1$. The distributional residue gives \cite[vol.~I, ch.~III, sec.~2.4]{gelfand1964generalized}
\begin{equation}\label{eq:res}
\mathop{\mathrm{Res}}_{\Delta_F=4}\,(-P^2+i0)^{-\Delta_F/2}=-2\pi^2i\,\delta^4(P)\qquad\Rightarrow\qquad\tilde\cA_\varepsilon=-\frac{1}{2\pi^2i}\mathop{\mathrm{Res}}_{\Delta_F=4}G_\varepsilon ,
\end{equation}
with $\mathcal M=F|_{P=0}$. The second equality assumes $\mathrm{rank}\,dP=4$ and smooth remaining factors at $P=0$, with the rest of the integral regular at $\Delta_F=4$. Intersecting singularities require a joint prescription. A gauge-invariant local source is problematic in gravity.

\paragraph{Comparison with existing constructions.} The following constructions reproduce features of Euclidean CFT correlators by modifying the assumptions of section~\ref{sec:trans}.
\begin{center}\small
\renewcommand{\arraystretch}{1.2}
\begin{tabular}{@{}>{\raggedright}p{6.6cm}>{\raggedright\arraybackslash}p{7.6cm}@{}}
\toprule
construction & difference from the massless S-matrix\\
\midrule
form factors from chiral algebras \cite{Costello:2022wso} & a local operator absorbs the momentum\\
amplitudes on Burns space \cite{Costello:2022jpg,Costello:2023hmi} & curved background\\
dilaton background, Liouville theory \cite{Stieberger:2022zyk} & point source and a dilaton propagator proportional to $1/P^2$\\
leaf amplitudes \cite{Melton:2023bjw} & translation invariance is restored in the sum over slices\\
regular amplitudes \cite{Liu:2025voe} & external particles off the massless shell\\
\bottomrule
\end{tabular}
\end{center}
For a proposed dual of the massless S-matrix one can test the exponents and coefficients of section~\ref{sec:coef} at contributing pinches. Recovering scattering from eq.~\eqref{eq:G} requires the signed prescription above. De Boer, Hartong, Obers and Vandoren proposed a Carrollian theory whose non-local interaction encodes hard scattering \cite{deBoer:2026zlb}, much as $\mathbb S$ does here. Mol studied another notion of locality for multiparticle operators along the generators of null infinity \cite{Mol:2026hco}.

\section{Conclusion and outlook}\label{sec:disc}
At any coupling, momentum conservation forces a connected massless celestial amplitude with $n\ge4$ in a fixed channel to vanish on an open set of non-coincident points. If it is non-zero elsewhere on this domain, it must be singular at some non-coincident points. This suggests that such non-analyticity is intrinsic to the corresponding celestial CFT correlators.

For $n\ge5$ at tree level in a local theory, every generic real singular hypersurface at non-coincident points requires a network of touching circles. A regular pinch describes classical scattering in $\dS$. We found the channel constraints at regular pinches and computed the leading terms at isolated pinches with a regular rescaled integral. At generic weights, logarithms and extra collinear pinches can modify the power law starting at eight points.

At a regular tangency, gluing lower-point amplitudes gives the cut wherever the product is well defined. Under the assumptions of section~\ref{sec:recon}, the full singular expansions at tangencies and on both collinear branches, for all channels and weights, determine the rational tree-level amplitudes of Yang--Mills theory and Einstein gravity with $n\ge6$.

We proposed conditions on celestial correlators in section~\ref{sec:cond}. Outgoing correlators with a source can remain analytic. With signs and Feynman prescription fixed before integration, eq.~\eqref{eq:res} gives the momentum-conserving amplitude when the pullback and residue are well defined.

The following problems are open.

\emph{Loops.} The Landau networks remain candidates at loop level, but loop amplitudes have further singularities. A first step is the generalization of eq.~\eqref{eq:glue} to several internal particles.

\emph{Infrared divergences.} The statements about $\mathbb S$ in section~\ref{sec:halves} are formal for gauge theory and gravity. A precise version needs dressed states, and in gravity it must include the soft graviton mode.

\emph{Causality.} The $i0$ prescription fixes the relative signs of the active multipliers at regular pinches. On a generic real singular hypersurface it also excludes triple joints of circles with distinct tangents. A derivation from a causality condition on the map $\mathbb S$ alone is not known to us.

\emph{Construction from the sphere.} We lack a construction satisfying section~\ref{sec:cond} independently of the S-matrix. Equation~\eqref{eq:G} suggests starting from an ordinary CFT for outgoing operators with a source. One would also need a prescription for the signed energy contours and propagators that gives the residue \eqref{eq:res} in each channel.

\emph{Higher codimension.} We have not studied singularities on subsets of real codimension two, where complex components of the singular locus touch the real positions. The local form at the intersection of two tangencies is also not known.

\acknowledgments

Yang Li is supported by a Technion postdoctoral fellowship. I used GPT-6.3 Astra (OpenAI) and Claude Opus 5.5 (Anthropic) to assist with
analytical calculations, the development of computational scripts,
and manuscript preparation. I reviewed and edited the resulting
material and take full responsibility for the scientific content
of the paper.

The code and data for the numerical and finite-field checks are available at\newline
\url{https://github.com/leey0342-dotcom/celestial-landau}.

\appendix
\section{Singular hypersurfaces for all trees}\label{app:proof}
We classify the generic real singular hypersurfaces allowed by eqs.~\eqref{eq:limits} and \eqref{eq:ratios} at distinct positions, passing to subsequences as needed.

\paragraph{Angular momenta.} For a line $K$ that joins $v$ and $w$, let $P_K$ be the sum of the outgoing momenta on the side of $v$, so $Y_w-Y_v=2\beta_K P_K$. Momentum conservation at $v$ reads
\begin{equation}\label{eq:consv}
\sum_{i\,\text{at}\,v}\sigma_iq_i=\sum_{K:\,v\to w}P_K .
\end{equation}
An outer vertex $v$ has one line, so
\begin{equation}
Y_v\cdot P_K=\sum_{i\,\text{at}\,v}\sigma_i\,Y_v\cdot q_i\to0,\qquad
Y_w\cdot P_K=Y_v\cdot P_K+2\beta_K P_K^2\to0 .
\end{equation}
Going inward with eq.~\eqref{eq:consv},
\begin{equation}\label{eq:YP}
Y_v\cdot P_K\to0,\qquad Y_w\cdot P_K\to0\qquad\text{for every line }K\text{ from }v\text{ to }w .
\end{equation}
To obtain the limits in eq.~\eqref{eq:Ldef}, note that $q_i,\partial_{z_i}q_i,\partial_{\zb_i}q_i$ span $q_i^\perp$. Subtract from $\sigma_iY_v$ a multiple of the moving $q_i$ to set its pairing with a fixed timelike vector to zero. The other three pairings converge by eq.~\eqref{eq:limits}, so this representative converges to $T_i$ and
\begin{equation}
L_i\to T_i\wedge q_i,\qquad T_i\cdot q_i=0,\qquad \xi_i=T_i\cdot\partial_{z_i}q_i,\qquad \bar\xi_i=T_i\cdot\partial_{\zb_i}q_i ,
\end{equation}
and $\xi_i=\bar\xi_i=0$ if and only if $T_i\wedge q_i=0$. We call particle $i$ \emph{active} if $L_i\not\to0$. The wedge product of $Y_v$ with eq.~\eqref{eq:consv} gives
\begin{equation}\label{eq:consL}
\sum_{i\,\text{at}\,v}L_i=\sum_{K:\,v\to w}L_K,\qquad\text{hence}\qquad L_K=\sum_{i\in I_K}L_i ,
\end{equation}
so every $L_K$ is finite. For the counting argument we delete lines with $L_K\to0$.

At a generic point of a real singular hypersurface $D=0$ choose a non-zero real analytic wavefront covector \cite{kashiwara2003modules,Schultka:2019microlocal}. The conjugate angular pairings give real $T_i$, hence real limiting $L_i,L_K$. We will show that
\begin{equation}
\xi_i=\lambda\,\partial_{z_i}D,\qquad\bar\xi_i=\lambda\,\partial_{\zb_i}D,\qquad D\ \text{real},
\end{equation}
with a common real factor $\lambda$.

\paragraph{Lines.} Let $\hat Y_v=\lim Y_v/|Y_v|$ for the Euclidean norm, omitting identically zero vertices with no active incidence. For $L_K\not\to0$ and non-parallel $\hat Y_v,\hat Y_w$ we have
\begin{equation}\label{eq:Lsize}
L_K=\frac{Y_v\wedge Y_w}{2\beta_K}\qquad\Rightarrow\qquad\frac{|Y_v|\,|Y_w|}{|\beta_K|}\ \text{tends to a finite nonzero limit}.
\end{equation}
So eq.~\eqref{eq:YP} times $2\beta_K/(|Y_v||Y_w|)$ is
\begin{equation}
\frac{Y_v\cdot Y_w-Y_v^2}{|Y_v|\,|Y_w|}\to0,\qquad\frac{Y_w^2-Y_v\cdot Y_w}{|Y_v|\,|Y_w|}\to0 .
\end{equation}
Take $r=\lim|Y_v|/|Y_w|$, exchanging $v,w$ if needed.
\begin{itemize}
\item $0<r<\infty$: then $\hat Y_v\cdot\hat Y_w=r\hat Y_v^2$ and $\hat Y_w^2=r\,\hat Y_v\cdot\hat Y_w$, so
\begin{equation}
(\hat Y_w-r\hat Y_v)^2=0,\qquad(\hat Y_w-r\hat Y_v)\cdot\hat Y_v=0,\qquad L_K\propto\hat Y_v\wedge(\hat Y_w-r\hat Y_v).
\end{equation}
\item $r=0$: then
\begin{equation}
\hat Y_w^2=0,\qquad\hat Y_v\cdot\hat Y_w=0,\qquad L_K\propto\hat Y_v\wedge\hat Y_w .
\end{equation}
\end{itemize}
In either case the limiting plane has a null vector orthogonal to it. Since $L_K$ has a real limit, the plane is defined over the reals. Lorentz signature gives a unique real null direction,
\begin{equation}\label{eq:nullplane}
L_K\to T_K\wedge q(z_K),\qquad T_K\cdot q(z_K)=0 .
\end{equation}
Here $T_K$ represents a tangent vector at $z_K$. We contract lines with $\hat Y_v\parallel\hat Y_w$.

\paragraph{Vertices.} Let $a$ run over active particles and surviving lines at $v$, with \emph{marked points} $z_a$. Each plane $L_a$ contains $\hat Y_v$ after complexification and has no real timelike vector,
\begin{equation}
\big(xT_a+y\,q(z_a)\big)^2=x^2T_a^2\ge0\qquad(x,y\ \text{real}).
\end{equation}
Two distinct incident planes thus meet along a real null or spacelike direction. For counting we choose a real representative of $\hat Y_v$.
\begin{itemize}
\item \emph{Circle}: $\hat Y_v^2>0$. All marked points lie on this circle, and eq.~\eqref{eq:consL} becomes
\begin{equation}
L_a=c_a\,\hat Y_v\wedge q(z_a),\qquad\hat Y_v\wedge\sum_ac_aq(z_a)=0\quad\Rightarrow\quad\sum_ac_a\,q(z_a)=0,
\end{equation}
where $c_a$ includes the line sign in eq.~\eqref{eq:consL}. The sum is both parallel and orthogonal to $\hat Y_v$, hence zero. Combining coincident marks leaves either none or at least four, since any three distinct real null directions are independent.
\item \emph{Point}: $\hat Y_v\parallel q(z_0)$, or all planes at $v$ coincide. All marked points are at one point $z_0$, and
\begin{equation}
\sum_aT_a=0\quad\text{modulo }q(z_0).
\end{equation}
\end{itemize}
Group coincident marks on a circle into a point, detaching a group if $\sum c_a=0$. This leaves a forest. A component of points alone has at most one particle, hence no net angular momentum and, by leaf elimination, no surviving lines.

We call each connected set of lines with $z_K=z_0$ a \emph{joint}. It connects $k$ circles through $z_0$ and at most one active particle there. Summing eq.~\eqref{eq:consL} over a joint without a particle cancels the internal lines, giving
\begin{equation}\label{eq:joint}
\sum_{v=1}^kc_v\,\hat Y_v=0\quad\text{modulo }q(z_0),
\end{equation}
with $c_v\ne0$ the aggregate coefficient on circle $v$. In $q(z_0)^\perp/q(z_0)$ this requires tangency for $k=2$. One circle and one particle simply place the particle on the circle.

\paragraph{Counting.} At fixed incidence data let $\mathcal C$ be the full linear space of reduced balances, allowing zero coefficients. Varying the configuration gives on each circle
\begin{equation}
\sum_ac_a\,\hat Y_v\cdot\delta q(z_a)=-\delta\hat Y_v\cdot\sum_ac_a\,q(z_a)=0 .
\end{equation}
At a joint without a particle, eq.~\eqref{eq:joint} and $q(z_0)\cdot\delta q(z_0)=0$ give
\begin{equation}
\sum_vc_v\,\hat Y_v\cdot\delta q(z_0)=0 .
\end{equation}
At a joint with a particle the sum gives its angular pairing up to sign. After cancellation, every solution annihilates the projected tangent, $\sum_i(\xi_i\delta z_i+\bar\xi_i\delta\zb_i)=0$. The map to particle covectors is injective. If they vanish, a leaf circle has only $c\,q(z_0)=0$ left. At each joint the last coefficient likewise vanishes. Iterate inwards. Stratify the finitely many real semialgebraic incidence spaces with a normalized non-zero solution by constant rank of the projection $\pi$ to positions. Thus $\mathrm{rank}\,d\pi\le2n-\dim\mathcal C$. Lower-dimensional images miss generic hypersurface points, so the rank there is $2n-1$, $\xi\propto dD$ and $\dim\mathcal C=1$.

At a joint with a particle, $T_i$ can balance any sum. Independent rescalings of the branches thus exclude $k\ge2$, just as independent rescalings exclude disconnected components. The $V$ circles with $n_v$ distinct marks and the remaining joints of $k_j$ circles form a tree,
\begin{equation}\label{eq:jtree}
\sum_j(k_j-1)=V-1 .
\end{equation}
Any three marks on a circle give independent rays, leaving $n_v-3$ coefficients. Eq.~\eqref{eq:joint} imposes one condition for $k_j=2$ and at most two otherwise. Hence
\begin{equation}
\dim\mathcal C\;\ge\;\sum_v(n_v-3)-\sum_{k_j=2}1-\sum_{k_j\ge3}2\;=\;1+\sum_v(n_v-4)+\sum_{k_j\ge3}(k_j-3) .
\end{equation}
Both sums are non-negative, so
\begin{equation}
\dim\mathcal C=1\qquad\Rightarrow\qquad n_v=4\ \text{for every circle},\qquad k_j\in\{2,3\}.
\end{equation}
For $J_k$ joints of $k$ circles the number of active particles is
\begin{equation}
h=4V-\sum_jk_j=2V+2+J_3 .
\end{equation}
Root the tree at a circle. The root has three parameters, each joint one on its parent and each child circle one at a tangency or two at a triple joint. Including the particles gives $3+2J_2+5J_3+h+2(n-h)=2n-1$. Equating any particle to a joint costs at least one parameter, even for an inactive particle. So does coincidence of tangent circles. Generically $J_3=0$ therefore gives precisely the networks of section~\ref{sec:cand}.

\paragraph{Joints of three circles.} To exclude $J_3>0$ we use momentum conservation on the original tree, restoring all deleted and contracted lines. We use eq.~\eqref{eq:ratios} to compare the flows \eqref{eq:flow} at the same scale.

Three parallel tangents would give $\dim\mathcal C\ge2$, and exactly two parallel tangents violate eq.~\eqref{eq:joint}. Thus the planes change across a triple joint. This requires some $\hat Y_v\parallel q(z_0)$, since otherwise these two vectors fix the plane. On the original tree let $R$ be the full connected component of vertices with $\hat Y_v\parallel q(z_0)$ containing such a change. Choose $m\cdot q(z_0)=1$. Define the \emph{flow} from $v$ to $w$ by
\begin{equation}\label{eq:flow}
\phi_K=m\cdot P_K=\frac{B_w-B_v}{2\beta_K},\qquad B_v=m\cdot Y_v ,
\end{equation}
and the \emph{drop} by $|B_w-B_v|$. On $R$, $Y_v=B_v(q(z_0)+o(1))$ with complex $B_v$. Take a subsequence on which all relevant modulus ratios have limits in $[0,\infty]$.
\begin{itemize}
\item[(i)] \emph{Particles at $v\in R$.} Since $z_i\neq z_0$, particle $i$ is not active, and
\begin{equation}
|B_v|\,|\sigma_i|\sim|Y_v\wedge\sigma_iq_i|\to0\qquad\Rightarrow\qquad|\sigma_i|\ll\frac1{|B_v|}.
\end{equation}
\item[(ii)] \emph{Lines from $v\in R$ to $u\notin R$.} Call $u$ a \emph{ground} vertex if $|Y_u|\ll|Y_v|$. Otherwise $L_K\not\to0$ would imply $\hat Y_u^2=\hat Y_v\cdot\hat Y_u=0$ by the line analysis, impossible for a plane defined over the reals. Thus for a non-ground exit
\begin{equation}
|P_K|\,|Y_v|\lesssim\frac{|Y_u|\,|Y_v|}{2|\beta_K|}\sim|L_K|\to0\qquad\Rightarrow\qquad|P_K|\ll\frac1{|B_v|}.
\end{equation}
\item[(iii)] \emph{Exits with $L_K\not\to0$.} Then $u$ is ground, so $|B_u-B_v|\sim|B_v|$. By eq.~\eqref{eq:Lsize},
\begin{equation}
|\phi_K|\sim\frac{|Y_v|}{|\beta_K|}\sim\frac1{|Y_u|},\qquad|\phi_K|\,|B_u-B_v|\sim\frac{|Y_v|}{|Y_u|}\to\infty .
\end{equation}
\end{itemize}
Projecting eq.~\eqref{eq:consv} on $m$ gives
\begin{equation}\label{eq:source}
\sum_{K:\,v\to w}\phi_K=j_v,\qquad|j_v|\ll\frac1{|B_v|}\qquad(v\in R),
\end{equation}
where we keep lines within $R$ and to ground, absorbing (i) and non-ground exits in (ii) into $j_v$.

\emph{Largest flow.} Some $L_K\not\to0$ exits $R$, else leaf elimination in eq.~\eqref{eq:consL} gives zero throughout $R$. By (iii) we can take the largest $|\phi_K|=F$ among lines with $|\phi_K||B_w-B_v|\to\infty$. Contract lines with
\begin{equation}
|B_w-B_v|\lesssim\frac1F ,
\end{equation}
and ground all clusters with $|B_v|\lesssim1/F$, including those merged with ground. The maximizing edge survives. On the remaining graph
\begin{equation}\label{eq:rest}
|B_w-B_v|\gg\frac1F\ \Rightarrow\ |\phi_K|\lesssim F,\qquad\qquad|B_v|\gg\frac1F\ \Rightarrow\ |j_v|\ll F .
\end{equation}
A larger flow would contradict maximality. Sources add under contraction, with potential differences $O(1/F)$ within clusters.

\emph{Weighted average.} Cut at ground and take the connected component of lines with $|\phi_K|\sim F$ containing the maximizing edge. Let $\delta$ be its largest drop. For drops comparable to $\delta$,
\begin{equation}
|\beta_K|=\frac{|B_w-B_v|}{2|\phi_K|}\sim\frac{\delta}{F},\qquad\text{so}\qquad\frac{\beta_{K'}}{\beta_K}\to\text{a positive number}
\end{equation}
by eq.~\eqref{eq:ratios}. Contract drops $\ll\delta$ in this component. Adjacent omitted flows are $\ll F$. Summing eq.~\eqref{eq:source} over each cluster away from ground and multiplying by $2\beta_{K'}/\delta$ for a fixed retained line $K'$ gives
\begin{equation}\label{eq:average}
\sum_{K:\,v\to w}\frac{\beta_{K'}}{\beta_K}\,\frac{B_w-B_v}{\delta}\to0
\end{equation}
with positive limiting weights. Clusters meeting ground have vanishing normalized potential, since for a ground vertex
\begin{equation}
\frac{B_u}{\delta}\to0,\qquad\text{since}\quad|B_u|\ll|B_u-B_v|\le\delta\quad\text{or}\quad|B_u|\lesssim\frac1F\ll\delta .
\end{equation}
Without ground first subtract a reference potential. Along finite paths the normalized potentials are now bounded. The maximum principle for their limiting real and imaginary parts gives a constant, contradicting the surviving unit drop. Thus \emph{every generic real singular hypersurface at non-coincident points lies on a Landau network}.

\section{Coefficients and residues}\label{app:coef}
We give the steps that were omitted in sections~\ref{sec:coef} and~\ref{sec:recon}.

\paragraph{Walls.} For a monomial $\mathcal S(\varepsilon\tau)=\mathcal S(\varepsilon)\prod_s\tau_s^{d_s}$ we set $\tau_s=t_s/|\gamma_s|$, $x_s=\varepsilon_s\sgn\gamma_s$ and $c=\mp\varepsilon_m$, so that
\begin{equation}
\prod_sd\tau_s\,\tau_s^{b_s-1}=\prod_s|\gamma_s|^{-b_s}\,dt_s\,t_s^{b_s-1},\qquad
\delta\Big(\sum_s\varepsilon_s\gamma_s\tau_s\pm\varepsilon_m\Big)=\delta\Big(\sum_sx_st_s-c\Big).
\end{equation}
Let $S_-=\{s:x_s=\sgn c\}=\{s:\varepsilon_m\varepsilon_s\gamma_sD_H<0\}$, $b_S=\sum_Sb_s$ and $b_{S_-}=\sum_{S_-}b_s$. First suppose both sign sets are non-empty. If $t'$ is the sum of the $t_s$ outside $S_-$, those in $S_-$ add up to $t=|c|+t'$. At fixed $t$ the integral over the $t_s$ in $S_-$ gives $t^{b_{S_-}-1}\prod_{S_-}\Gamma(b_s)/\Gamma(b_{S_-})$, and similarly for the others at fixed $t'$. The $t'$ integral is a Beta function, so with $\Gamma(b_{S_-})\Gamma(1-b_{S_-})=\pi/\sin(\pi b_{S_-})$ we obtain
\begin{equation}\label{eq:dirichlet}
\begin{split}
\int_{\mathbb R_+^S}\prod_s&dt_s\,t_s^{b_s-1}\,\delta\Big(\sum_sx_st_s-c\Big)\Big|_{\rm sing}\\
&=\frac{\prod_s\Gamma(b_s)}{\Gamma(b_{S_-})\Gamma(b_S-b_{S_-})}\int_0^\infty dt'\,t'^{\,b_S-b_{S_-}-1}(|c|+t')^{b_{S_-}-1}\\
&=\frac{\sin(\pi b_{S_-})}{\pi}\,\Gamma(1-b_S)\prod_s\Gamma(b_s)\,|c|^{b_S-1} .
\end{split}
\end{equation}
For $S_-=\varnothing$ the integral vanishes, while $S_-=S$ gives a single simplex. Both agree with the last line by continuation. Since $|c|=1$, this gives eq.~\eqref{eq:cwall}.

\paragraph{General Landau networks.} With a Schwinger parameter $T$ the integral over $x$ in section~\ref{sec:coef} is Gaussian,
\begin{equation}
\begin{split}
\frac{\Gamma(V-1)}{(\Psi+i0)^{V-1}}&=(-i)^{V-1}\int_0^\infty dT\,T^{V-2}\,e^{iT(\Psi+i0)},\\
\int d^{3V-5}x\;e^{\frac i2Tx^T\mathcal Hx}&=\Big(\frac{2\pi}{T}\Big)^{\frac{3V-5}2}\frac{e^{i\pi(3V-5-2n_-)/4}}{\sqrt{|\det\mathcal H|}},
\end{split}
\end{equation}
with $n_-$ the number of negative eigenvalues of $\mathcal H$. With the $T$ integral
\begin{equation}\label{eq:schwinger}
\int_0^\infty dT\,T^{\frac{3-V}2-1}\,e^{iT(\Psi_*+i0)}=e^{i\pi(3-V)/4}\,\Gamma\Big(\frac{3-V}2\Big)(\Psi_*+i0)^{\frac{V-3}2}
\end{equation}
the result is eq.~\eqref{eq:cgen} with the phase $e^{-i\pi n_-/2}$. We now show that $\mathcal H$ is non-degenerate and that $n_-=2V-3$, so the phase is $-i\,(-1)^V$.

\paragraph{The Hessian.} $\mathcal H$ is non-degenerate at every Landau network with four distinct marked points on each circle. A null vector is a first-order change of energies, $\beta_K$ and $Y_v$ at fixed positions that preserves eqs.~\eqref{eq:landau}, so
\begin{equation}\label{eq:null}
\delta Y_v\cdot q_i=0\quad(i\text{ on circle }v),\qquad
(\delta Y_w-\delta Y_v)\cdot P_K=2\,\delta\beta_K\,P_K^2+\beta_K\,\delta(P_K^2)=0 .
\end{equation}
An outer circle has three particles, so $\delta Y_v=c_vY_v$ and $\delta Y_v\cdot P_K=0$ there, and the second equation gives $\delta Y_w\cdot P_K=0$ on the next circle. Going inward, $\delta Y_v$ is orthogonal to at least three null vectors on each circle, so $\delta Y_v=c_vY_v$ everywhere, and
\begin{equation}
2\beta_K\,\delta P_K=(c_w-c_v)\,Y_v+2(c_w\beta_K-\delta\beta_K)\,P_K .
\end{equation}
On an outer circle $\delta P_K$ is a combination of its $q_i$, so $Y_v\cdot\delta P_K=Y_v\cdot P_K=0$. Since $Y_v^2>0$,
\begin{equation}
(c_w-c_v)\,Y_v^2=0\qquad\Rightarrow\qquad c_w=c_v,\qquad\delta P_K\propto P_K .
\end{equation}
Going inward, the same holds on every line. The four null momenta at a circle obey a single linear relation, so only the overall scales of the energies and of the $\beta_K$ can change. Both scales are fixed in eq.~\eqref{eq:cgen}. So the Gaussian integral over $x$ is finite, and eq.~\eqref{eq:cgen} holds at every such network.

On the $V-1$ energy directions keeping all $s_K$ stationary, $\delta P_K$ is orthogonal to the null vector $P_K$ and hence spacelike or parallel to it. Equality for every line would give only the excluded overall rescaling. The restriction is therefore negative definite for positive $\beta_K$. The other $2(V-2)$ directions pair energy and parameter variations with opposite signs, giving $n_-=2V-3$.

\paragraph{Soft particles.} Propagators differing by soft emissions from an on-shell line have shifts linear in the soft energies and independent of $x$ to leading order. At unit powers keep a common $\epsilon>0$. For particle $7$ soft at the tangency of $(z_1z_2z_3)$ and $(z_4z_5z_6)$,
\begin{equation}
\begin{split}
\frac{1}{(s_{123}+i\epsilon)(s_{1237}+i\epsilon)}&=\frac{1}{s_{1237}-s_{123}}\Big(\frac{1}{s_{123}+i\epsilon}-\frac{1}{s_{1237}+i\epsilon}\Big),\\
s_{1237}&\simeq s_{123}+(c_L-c_R)\,\omega_7,\qquad c_{L,R}=\varepsilon_7\,Y_{L,R}\cdot q_7 .
\end{split}
\end{equation}
The first term attaches $7$ to $R$, the second to $L$. Take the continuous value of the divided difference at equal arguments. The difference of invariants carries no independent $i0$. Combine assignments before taking boundary values and retain the original product at non-unit powers. In general an assignment $a$ gives
\begin{equation}
\mathcal S_a=\prod_v\mathcal S_v,\qquad\Psi_*\to\Psi_*+\sum_{s\in S}c^a_s\omega_s,\qquad c^a_s=\varepsilon_s\,Y_{a(s)}\cdot q_s ,
\end{equation}
and $\sum_K\beta_K=1$. For a monomial $\mathcal S_a$ each soft energy gives
\begin{equation}
\int_0^\infty d\omega_s\,\omega_s^{b_s-1}\,e^{iTc^a_s\omega_s}=\frac{\Gamma(b_s)}{(T|c^a_s|)^{b_s}}\,e^{\frac{i\pi}2b_s\sgn c^a_s} .
\end{equation}
This shifts the power of $T$ in eq.~\eqref{eq:schwinger}, so in eq.~\eqref{eq:cgen}
\begin{equation}\label{eq:csoft}
\begin{split}
\Gamma\Big(\frac{3-V}2\Big)(\Psi_*+i0)^{\frac{V-3}2}\;\to\;{}&\Gamma\Big(\frac{3-V}2-\sum_Sb_s\Big)(\Psi_*+i0)^{\sum_Sb_s+\frac{V-3}2}\\
&\times\sum_a\mathcal S_a(\varepsilon)\prod_{s\in S}\frac{\Gamma(b_s)}{|c^a_s|^{b_s}}\,e^{-i\pi b_s\theta(-c^a_s)} ,
\end{split}
\end{equation}
with $\theta$ the step function and $b_s$ the exponents of each term. Here $R_*$ in eq.~\eqref{eq:cgen} multiplies each $\mathcal S_a$ in the sum. If the leading soft product vanishes identically before evaluation at the saddle, we integrate the first non-zero homogeneous term of the residue as in section~\ref{sec:coef}. At a given soft degree the sum $\sum_Sb_s=\sum_S\Delta_s+d_S$ is the same for all terms, so the power of $\Psi_*$ is $e$ of eq.~\eqref{eq:main}. If $\mathcal S_a$ has multi-particle denominators, we keep the integral over the $\omega_s$. Only the spurious poles in differences of shifts cancel in the sum. Genuine soft denominators retain their inherited prescription.

\paragraph{Collinear internal lines.} We integrate over the neighbourhood of the configuration \eqref{eq:collconf}. Let $X$ be the unit normal to $q_a,q_b,q_c$, and $\delta=|X\cdot q_j|\propto|D_{abcj}|$. The momentum $P_A$ is orthogonal to $X$. With its light-cone component $k_-$ and its transverse component $k_\perp$, at $|\sigma_j|=1$,
\begin{equation}
s_A=-x\,k_--k_\perp^2+x^2\delta^2,\qquad s_B=(1-x)\,k_--k_\perp^2-x(2-x)\,\delta^2 .
\end{equation}
For $0<x<1$ the poles in $k_-$ lie on opposite sides of the contour, so
\begin{equation}
\int dk_-\,\frac1{(s_A+i0)(s_B+i0)}=\frac{2\pi i}{k_\perp^2+x^2\delta^2},\qquad
\int dk_\perp\,\frac{2\pi i}{k_\perp^2+x^2\delta^2}=\frac{2\pi^2i}{x\,\delta} .
\end{equation}
For the scalar tree $1/(s_{123}s_{4567})$ with $j=8$ this gives
\begin{equation}\label{eq:collterm}
\begin{split}
\tilde\cA_\varepsilon&\supset\frac{i\pi^2}{|D_{1238}|}\,\frac{\prod_{i=1}^3|u_i|^{\Delta_i-1}\prod_{i=4}^7|u_i|^{\Delta_i-1}}{|D_{4567}|}\;B\Big(\sum_{i=1}^3\Delta_i-3,\,\sum_{i=4}^7\Delta_i-3\Big),\\
&\qquad\sum_{i=1}^3u_iq_i=\sum_{i=4}^7u_iq_i=-q_8 ,
\end{split}
\end{equation}
with $B$ the Beta function, initially for positive real parts of both arguments. The factor $1/|D_{1238}|$ describes the approach to the wall from either side. We evaluate its coefficient, including the $u_i$, on the wall $D_{1238}=0$. At endpoint resonances, e.g.\ $\sum_{i=4}^7\Delta_i=3$, combine the soft and collinear regions before specialization. Logarithms can result. Smearing $1/|D_{1238}|$ across the wall requires a distributional extension such as a specified finite part. Mellin weights alone do not regulate this interior pinch. The gluon vertex is linear in $k_\perp$ and $x\,X\cdot q_j$. The odd part integrates to zero, leaving a term proportional to $\sgn D_{abcj}$. The quadratic graviton vertex gives $|D_{abcj}|$.

For $|A|\ge4$ fix $x$ away from $0$ and $1$. Let $G(D)=c^\pm|D|^{e_A}$ be a singular term of the $A\cup\{j\}$ amplitude on a network with $j$ active. Assume $D$ varies to first order with the direction of $j$. Write the transverse momentum of $P_A$ as $k=(k_\parallel,k_\perp)$ with $k_\parallel$ along this gradient. To leading order $D$ shifts to $D+\kappa k_\parallel$, with $\kappa>0$. The $k_-$ integral gives $1/|k|^2$. The vertex is proportional to $k_\parallel+ik_\perp$ for gluons and its square for gravitons, up to complex conjugation. Working first where the convolution is locally integrable, then continuing in the weights, the $k_\perp$ integral gives $\pi\,\sgn k_\parallel$ and $2\pi|k_\parallel|$ up to analytic terms. The resulting interior contribution satisfies
\begin{equation}
\begin{split}
\text{gluons:}\quad&F(D)=\pi\int dk_\parallel\,\sgn(k_\parallel)\,G(D+\kappa k_\parallel)\quad\Rightarrow\quad F'(D)=-\frac{2\pi}{\kappa}\,G(D),\\
\text{gravitons:}\quad&F(D)=2\pi\int dk_\parallel\,|k_\parallel|\,G(D+\kappa k_\parallel)\quad\Rightarrow\quad F''(D)=\frac{4\pi}{\kappa^2}\,G(D),
\end{split}
\end{equation}
up to analytic terms at this order. For non-integer $e_A$ this gives $F\propto|D|^{e_A+1}$ for gluons and $F\propto|D|^{e_A+2}$ for gravitons, up to a sign. Integrating $1/D$ produces a logarithm. For $|A|=3$, $G\propto\delta(D)$ recovers the results above.

\paragraph{Residues of multiparticle poles.} In section~\ref{sec:recon} choose triples $A\subseteq I$, $B\subseteq\bar I$ on the lines $y=\mathrm{Im}\,z=0,1$ respectively, touching at infinity, with signs $+-+$ and $-+-$ from left to right and $z_r=0$ in the middle of $A$. Of the remaining legs $S$, place those in $I$ outgoing below $A$ and those in $\bar I$ incoming above $B$, with all positions otherwise generic. Conservation gives $U=\sum_I\sigma_i=\sum_{I\cap S}\omega_s y_s-\sum_{\bar I\cap S}\omega_s(y_s-1)\le0$ and $V=\sum_I\sigma_i|z_i|^2>0$ since one outgoing leg cannot suffice. Thus $\omega_r$ is bounded below at fixed total energy and $s_I=4(UV-|\sum_I\sigma_i z_i|^2)$ vanishes only with all soft energies zero. Vanishing zeroth and first moments on each triple and matching second moments fix a unique hard solution. By compactness $s_I$ stays negative away from this pinch for nearby positions. At $\omega_r=1$ solve conservation and complete the square in the remaining hard energy $w$,
\begin{equation}\label{eq:sIexact}
s_I=L-g\,x^2,\qquad L=\hat D-\sum_{s\in S}a_s\omega_s+O(2),\qquad a_s>0,\qquad\hat D\propto D_{A|B},
\end{equation}
where $x$ is $w$ shifted by an affine function of the $\omega_s$, $g>0$ is independent of them and $O(2)$ is quadratic in $\hat D,\omega_s$. The soft slopes follow from $U$ above. Thus $s_I<0$ throughout the disjoint side $\hat D<0$ near tangency. With $\rho$ the hard Mellin factors times the Jacobian, divide analytically near the pinch,
\begin{equation}
\rho N=E(\hat D,\omega)+x\,E'(\hat D,\omega)+s_I\,(\dots).
\end{equation}
Only $E$ contributes to the singular part on a symmetric interval, with $\int dx/s_I\sim-\pi/\sqrt{-gL}$. For its lowest terms $\sum_me_m\hat D^{k-|m|}\prod_s\omega_s^{m_s}$ set $b=\sum_S\Delta_s$. If $S\ne\emptyset$, take $\mathrm{Re}\,\Delta_s>0$, $\mathrm{Re}\,b<\tfrac12$. Differentiating $k$ times in $|\hat D|$ makes the rescaled soft integrals converge at infinity. Dirichlet integration and integration back modulo analytic terms give
\begin{equation}\label{eq:triang}
C\,|\hat D|^{\,b+k-\frac12}\sum_{|m|\le k}\frac{e_m}{(b+\frac12)_{|m|}}\prod_{s\in S}\frac{(\Delta_s)_{m_s}}{a_s^{m_s}},\qquad
C=(-1)^{k+1}\sqrt{\frac{\pi}{g}}\;\Gamma\big(\tfrac12-b\big)\prod_{s\in S}\frac{\Gamma(\Delta_s)}{a_s^{\Delta_s}},
\end{equation}
where $(y)_m=y(y+1)\cdots(y+m-1)$. Vary $\Delta_s$ compensating only with $\Delta_r$, so $\omega_r=1$ keeps $e_m$ fixed. The generic non-integer power is absent. Divide by $C$ before setting $\Delta_s=-v_s$ for non-negative integers $v_s$. Only $m_s\le v_s$ survive, with non-zero diagonal, so induction on $|v|$ gives $e_v=0$ for every $v$, hence $E=0$. Inserting $x$, a linear combination of $\omega_i/\omega_r$ with analytic coefficients, preserves vanishing by weight shifts. Its even remainder $LE'/g$ likewise vanishes, hence $E'=0$ and $N/s_I$ is regular.

\bibliographystyle{JHEP}
\bibliography{celestial}
\end{document}